\documentclass[fleqn,usenatbib]{mnras}

\usepackage{newtxtext,newtxmath}
\usepackage{orcidlink}
\usepackage[T1]{fontenc}
\usepackage{subcaption}
\usepackage{caption}

\DeclareRobustCommand{\VAN}[3]{#2}
\let\VANthebibliography\thebibliography
\def\thebibliography{\DeclareRobustCommand{\VAN}[3]{##3}\VANthebibliography}

\usepackage{graphicx}	
\usepackage{amsmath}	

\newcommand{\Lya}{Ly$\alpha$} 

\newcommand{\meanxHI}{$\langle x_{\rm{HI}} \rangle$}
\newcommand{\alphas}{$\alpha_{\rm s}$}

\newcommand{\logTtau}{$\log_{10}(T_{\tau})$}
\newcommand{\logDeltatau}{$\log_{10}(\Delta_{\tau})$}

\newcommand{\Ttau}{$T_{\tau}$}

\newcommand{\kms}{\ensuremath{{\rm km\,s^{-1}}}}

\newcommand{\magnitude}{$\rm M_{1450}$}

\newcommand\HI{\hbox{H$\,\rm \scriptstyle I$}}

\newcommand\HeII{\hbox{He$\,\rm \scriptstyle II$}}
\newcommand\HeIII{\hbox{He$\,\rm \scriptstyle III$}}

\title[Proximity zone temperatures]{Uncovering the intergalactic medium temperature in quasar proximity zones during reionisation with machine learning}

\author[F. Sawyer et al.]{Fiona Sawyer$^{1}\orcidlink{0009-0002-2270-5899}$\thanks{E-mail: fiona.sawyer@nottingham.ac.uk},
James S. Bolton$^{1}\,\orcidlink{0000-0003-2764-8248}$,
Luke Conaboy$^{1}\,\orcidlink{0000-0002-6580-7177}$,
George D. Becker$^{2}\,\orcidlink{0000-0003-2344-263X}$,
Frederick B. Davies$^{3}\,\orcidlink{0000-0003-0821-3644}$,
\newauthor
Martin G. Haehnelt$^{4}\,\orcidlink{0000-0001-8443-2393}$,
Laura C. Keating$^{5}\,\orcidlink{0000-0001-5211-1958}$,
Girish Kulkarni$^{6}\,\orcidlink{0000-0001-5829-4716}$,
and Ewald Puchwein$^{7}\,\orcidlink{0000-0001-8778-7587}$
\\
$^{1}$School of Physics and Astronomy, University of Nottingham, University Park, Nottingham, NG7 2RD, UK\\
$^{2}$Department of Physics and Astronomy, University of California, Riverside, CA 92521, USA\\
$^{3}$Max-Planck-Institut f\"ur Astronomie, K\"onigstuhl 17, D-69117 Heidelberg, Germany\\
$^{4}$Kavli Institute for Cosmology and Institute of Astronomy, Madingley Road, Cambridge, CB3 0HA, UK\\
$^{5}$Institute for Astronomy, University of Edinburgh, Blackford Hill, Edinburgh, EH9 3HJ, UK\\
$^{6}$Tata Institute of Fundamental Research, Homi Bhabha Road, Mumbai 400005, India\\
$^{7}$Leibniz-Institut f\"ur Astrophysik Potsdam, An der Sternwarte 16, 14482 Potsdam, Germany
}

\date{Accepted XXX. Received YYY; in original form ZZZ}

\pubyear{2026}

\begin{document}
\label{firstpage}
\pagerange{\pageref{firstpage}--\pageref{lastpage}}
\maketitle

\begin{abstract}
The thermal state of the intergalactic medium (IGM) offers a complementary, indirect probe of the timing of reionisation and the spectral shape of the ionising sources. However, measurements of the IGM temperature during hydrogen reionisation are complicated by a lack of \Lya{} transmission in the general IGM. In this work we therefore develop and test a deep-learning framework to make field-level inferences of the IGM temperature and density within the proximity zones of quasars towards the end of reionisation.  Our network can successfully recover these parameters at high resolution and with a precision comparable to earlier work using traditional summary statistics.  We also assess the performance of the network when dealing with the range of systematic uncertainties expected in observed spectra and test our modelling assumptions used in the construction of the training dataset. We find that accurate noise modelling is important, whereas continuum errors have only a small effect on our overall predictions. Our tests also highlight the critical need for a wide range of IGM thermal histories within a training dataset before accurate predictions can be made using observational data. 

\end{abstract}



\section{Introduction} \label{sec:intro}

The discovery of Little Red Dots \citep[LRDs,][]{Labbe23, Matthee24} and numerous faint active galactic nuclei \citep[AGN, e.g.][]{Harikane23, Maiolino24, Scholtz25, Labbe25} with JWST has reinvigorated debate about the contribution of supermassive black hole accretion to the reionisation photon budget \citep{Grazian2024, Madau24, Dayal25, Jiang25}. 
A contribution from AGN appears plausible \citep{Asthana24, Asthana25} and any photo-heating induced by hard, non-thermal ionising radiation will increase the temperature of the high redshift intergalactic medium (IGM).   On the other hand, it remains unclear what fraction of the hard ionising photons escape into the IGM \citep{Yue24, Kocevski25, Maiolino25}.
Independent measurements of the IGM thermal state from the \Lya{} forest therefore serve as a powerful indirect constraint on the sources of reionisation by placing a limit on the spectral shape and/or contribution of AGN \citep[e.g.,][]{Schaye00,Zaldarriaga02,Lidz10,Hiss18,Boera19,Wolfson21}. Fully AGN-driven reionisation models that assume unobscured, power-law spectral energy distributions typically result in early \HeII{} reionisation and gas temperatures that exceed the observational constraints by $\sim 10^{4}\rm\,K$ \citep{Basu2026}.

Measurements of the IGM temperature obtained at redshifts soon after reionisation has completed are also useful for constraining the \emph{timing} of reionisation \citep[e.g.,][]{Raskutti2012}.  This is because after reionisation the IGM will cool adiabatically on a Hubble timescale and eventually the thermal memory of reionisation will be erased \citep{Theuns02, Hui03}.   At $z\gtrsim 6$, IGM temperature measurements are possible by analysing high resolution ($R\sim 40\,000$) spectra of \Lya{} forest transmission within the proximity zones of bright quasars \citep{Becker2005}; the general \Lya{} forest is too opaque.  This complicates the interpretation of the measurements, however, as the local IGM temperature will be significantly affected by the ionising spectrum of the quasar.  The theoretical expectation is that a region of enhanced gas temperature is formed --  the so-called line of sight thermal proximity effect \citep{Miralda-Escude94,Theuns02, Tittley07, Meiksin10, Khrykin17} -- due to photo-heating from hydrogen reionisation \emph{and} the additional photo-heating from the ionisation of \HeII{} to \HeIII{} around the quasar.   Indeed, evidence for elevated IGM temperatures of $T\sim 4\times 10^{4}\rm \,K$ in quasar proximity zones that also exhibit evidence for a \Lya\ damping wing would strongly indicate the gas around the quasar has been very recently reionised \citep{Becker24,Sawyer25}.

Previously, \citet{Bolton12} measured the IGM temperature around seven quasars at $z \sim 6$ using Voigt profile fits to the \Lya{} transmission in quasar proximity zones.  They found a temperature at mean density of $ \log_{10}(T_0 \,/ \, \rm{K}) = 4.21 \pm 0.03$ at 68 per cent confidence, which is around $0.2$ dex hotter than the temperature in the general IGM at $z=5$--$6$ \citep{Becker11,Boera19,Gaikwad2020}. \citet{Bolton12} pointed to additional heating from the reionisation of \HeII{} to \HeIII{} as the likely source of the elevated IGM temperatures, thus providing the first evidence for the onset of \HeII{} reionisation.  They also used the temperature measurements as a function of distance to constrain the optically/UV bright lifetimes of the quasars.  No evidence of a decrease in temperature was observed over a scale of $\sim 5$ proper Mpc (pMpc) from the quasar systemic redshifts, providing a lower limit on the optically/UV bright lifetime of $t_{\rm q} \geq 10^{6.5}$ yr.

Over a decade on from this work it is therefore timely to revisit these IGM temperature measurements.  The ongoing discovery of high redshift quasars at $z>6$ with the Euclid wide survey \citep{Yang26}, combined with high resolution spectra with the GHOST spectrograph on the Gemini-South telescope \citep{Kalari24} and, in the longer term, the ANDES spectrograph on the Extremely Large Telescope \citep{Marconi24}, means the power of \Lya{} forest observations to constrain reionisation has significantly improved.  Concurrently, deep learning techniques now enable precise field-level predictions to be made from \Lya{} absorption in quasar spectra.  Examples include the reconstruction of optical depths from the transmitted flux \citep{Huang21}, the fitting of absorption lines and column density predictions \citep{Cheng22, Jalan24}, cosmological parameter prediction \citep{Maitra24, Chaves-Montero25}, as well as IGM temperature estimates \citep{Wang22, Nayak22, Chen23, Nasir24, Jin25}.  

In particular, recent work by \citet{Nasir24} has focussed on the IGM temperature after hydrogen reionisation.  These authors used the Sherwood-Relics simulations \citep{Puchwein23} to train a model that predicts the optical depth weighted temperature and normalised density in individual pixels along a simulated \Lya{} forest skewer.  \citet{Chen23} similarly used a convolutional neural network to recover the IGM temperature at a resolution of $\sim 1.4$ pMpc in simulated quasar proximity zones at $z = 5.9$ constructed from the Cosmic Reionisation on Computers (CROC) simulations \citep{Gnedin2016}.   Importantly, both these approaches to field-level measurements have the potential to provide much better spatial resolution, improved precision, and facilitate the recovery of gas temperatures from regions of low \Lya{} transmission where traditional approaches such as Voigt profile fitting fail to perform.  

In this work we build upon previous works by developing a neural network to predict IGM temperatures and normalised densities at high resolution from the \Lya{} transmission within quasar proximity zones at $z\sim 6$.  Our work extends on \citet{Nasir24} and \citet{Chen23} by carefully considering the broad range of systematic uncertainties that impact on the IGM temperature measurements from quasar proximity zones, including the signal-to-noise, uncertain continuum placement and the resolution of the observational data.  We also test the importance of physical assumptions made when constructing our simulation training set, including the role of quasar host haloes, patchy reionisation and the uncertain level of Jeans smoothing in the IGM.  

This paper is organised as follows.  In Section \ref{sec:sims} we describe the Sherwood-Relics simulations used to train and test our neural network. We then outline the network architecture in Section \ref{sec:network}. In Section \ref{sec:systematics} we test the performance of the model in the face of systematic uncertainties present in observed spectra, and in Section \ref{sec:model tests} we examine the sensitivity of the predictions to the different underlying physical models in our training dataset.  Finally, our conclusions are presented in Section \ref{sec: conclusion}.


\begin{figure*}
  \begin{minipage}{0.85\textwidth}
    \includegraphics[width=1.00\textwidth]{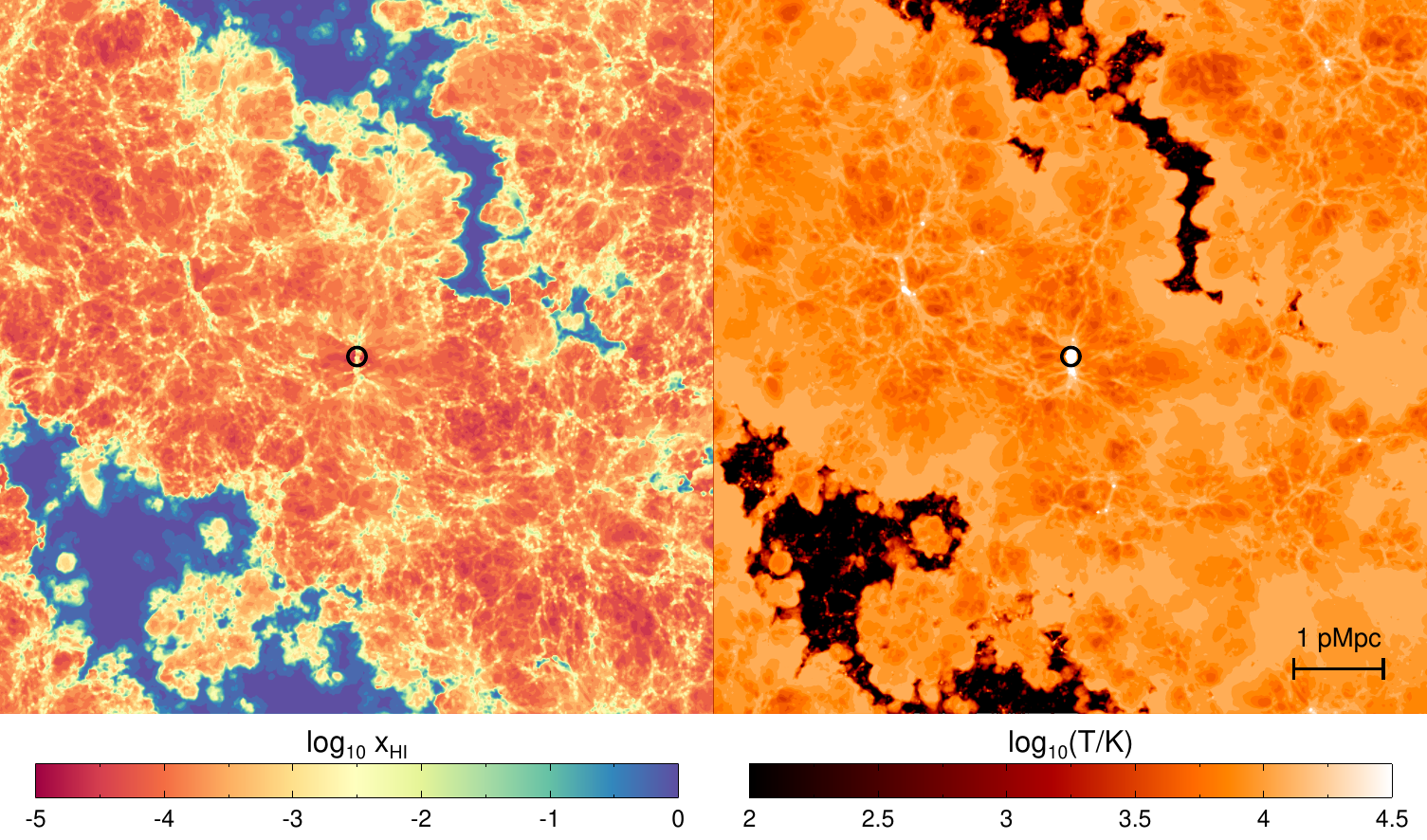}
  \end{minipage}
  \caption{Projected slice showing the logarithm of the neutral hydrogen fraction, $\log_{10} x_{\rm HI}$ (left panel) and gas temperature, $\log_{10}(T/\rm K)$ (right panel) in our fiducial simulation, centred on a halo with total mass $M_{\rm tot}=10^{11.7}\rm\,M_{\odot}$.  The slice is $40\,h^{-1}\rm\, cMpc$ on each side with a projected thickness of $400\,h^{-1}\rm\,ckpc$, and is drawn from our fiducial simulation at $z=6.4$ when the volume averaged neutral fraction is $\langle x_{\rm HI}\rangle=0.208$.  The black circle displays $3R_{\rm vir}$, where $R_{\rm vir}$ is the virial radius of the central halo.}
  \label{fig:qso slice}  
\end{figure*}

\section{Generation of simulated \Lya{} forest spectra} \label{sec:sims}

\begin{table*}
    \centering
    \begin{tabular}{c|c|c|c|c|c|c|c|c}
    \hline
     Name & $z_{\rm r}$ & $\langle T (z = 5.8) \rangle/ \rm 10^{4} \,K$ & $\langle x_{\rm{HI}} (z= 5.8) \rangle$ & UV background model \\
     \hline
    {\bf Fiducial} & {\bf 5.7 }& {\bf 1.14} & {\bf 0.013} & {\bf Patchy reionisation with hybrid RT} \\
     Homog & 5.7 & 0.97 &  0.011 & Homogeneous, paired with fiducial\\
     P19 & 6.0 & 1.11& $4 \times 10^{-5}$ &  \citet{Puchwein19} (P19) model \\
     P19-cold & 6.0 & 0.70& $6 \times 10^{-5}$ & Rescaled P19 \\
     P19-hot & 6.1 & 1.45&  $4 \times 10^{-5}$ & Rescaled P19 \\
     P19-late & 5.4 & 1.11 & 0.099 & Rescaled P19 \\
     P19-early & 6.7 & 1.03 & $3 \times 10^{-5}$ & Rescaled P19 \\
     P19-v-early & 7.5 & 1.00 & $3 \times 10^{-5}$ & Rescaled P19 \\
     \hline
    \end{tabular}
    \caption{Summary of the hydrodynamical simulations used in this work.  From left to right, the columns list the model name, the reionisation redshift (defined as the redshift where the volume averaged \HI{} fraction first falls below $10^{-3}$), the volume averaged temperature and \HI{} fraction at $z = 5.8$, and the method used for modelling the photoionisation of the IGM (see text for details).}
    \label{tab: Sherwood models}
\end{table*}

\begin{figure}
    \includegraphics[trim=0.0cm 0.0cm 0.2cm 0.1cm, clip,width = \linewidth]{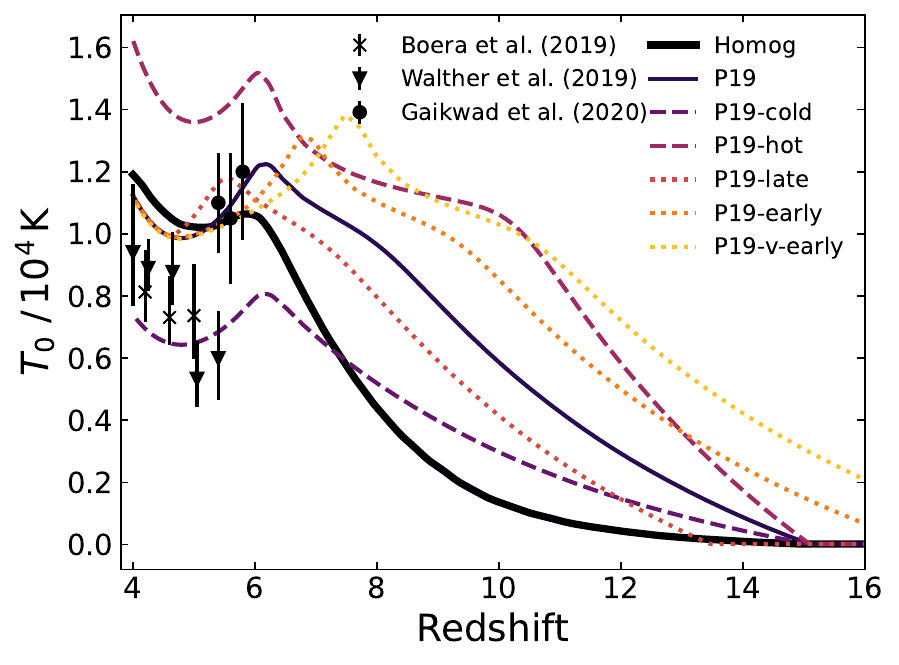}
    \vspace{-7mm}
    \caption{The volume averaged temperature at mean density, $T_0$, against redshift for each of the homogeneous simulations used in our dataset, as described in Table \ref{tab: Sherwood models}. Note that the ``Homog'' model, shown with the solid line, has a volume averaged gas temperature at mean density which is matched to that of our ``Fiducial'' patchy reionisation model \citep[see][for further details]{Puchwein19}. Observational measurements of $T_0$ from \citet{Boera19, Walther19a} and \citet{Gaikwad2020} are shown for comparison, where some points have redshifts that are offset slightly for clarity.}
    \label{fig: temp at mean density}
\end{figure}

\subsection{Hydrodynamical simulations}

The data used to train and test our neural network is from the Sherwood-Relics simulation suite, a set of cosmological hydrodynamical simulations that model the IGM both during and after reionisation. The simulations are outlined in Table \ref{tab: Sherwood models} and are described in more detail in \citet{Puchwein23}.  Our fiducial model is a $40h^{-1}\rm\,cMpc$ box with $2\times 2048^{3}$ gas and dark matter particles and incorporates inhomogeneous reionisation using a hybrid radiative transfer scheme based on the \textsc{aton} code \citep{Aubert08}.   This simulation has a reionisation history that is calibrated to match the observed distribution of the \Lya{} forest effective optical depth \citep{Bosman22}, with reionisation completing at $z<6$.  Note that because temperature information is encoded in the small scale structure of the \Lya{} forest, the high spatial resolution of the $40\,h^{-1}\rm\,cMpc$ box is necessary for modelling the \Lya{} forest \citep[e.g.,][]{Bolton2009,Doughty2023}.

\begin{table}
    \centering
    \begin{tabular}{c|c|c}
    \hline
        Redshift & ${\langle x_{\rm HI} \rangle}$ & ${\langle T \rangle} /  10^4 \  {\rm K}$ \\
        \hline
        5.6 & $10^{-4}$ & 1.12 \\
        5.8 & 0.013 & 1.14 \\
        6.0 & 0.058 & 1.11 \\
        6.2 & 0.128 & 1.03 \\
        6.4 & 0.208 & 0.936 \\
        \hline
    \end{tabular}
    \caption{The volume averaged neutral hydrogen fraction, $\langle x_{\rm HI}\rangle$, and gas temperature, $\langle T \rangle$, in our fiducial simulation as a function of redshift.  We sample outputs at different redshifts to model the effect of changing the initial $\langle x_{\rm HI}\rangle$ on the \Lya{} transmission in our simulated proximity zones.  All proper gas densities are rescaled to match our assumed quasar systemic redshift of $z=5.818$.} 
    \label{tab:sim redshifts}
\end{table}

The remaining models in Table~\ref{tab: Sherwood models} instead assume a spatially homogeneous UV background. The ``Homog'' model, listed in the second row of Table \ref{tab: Sherwood models}, has a volume averaged \HI{} fraction and gas temperature at mean density that is matched to the same quantities in our fiducial patchy reionisation simulation \citep[see also figure 2 and the associated discussion in][]{Molaro2022}. Comparing these two models therefore allows us to isolate the effect of the patchy ionisation and thermal state of the gas on \Lya{} forest observables.  The other simulations assume a range of thermal and ionisation histories based on the UV background (UVB) model from \citet{Puchwein19}.  The ``P19'' model uses the unmodified \citet{Puchwein19} synthesis UVB model where hydrogen reionisation completes at $z\sim 6$, 
whereas the ``P19-hot'' and ``P19-cold'' models have rescaled photoheating rates and the three models with varying reionisation histories employ a redshift scaling of both the photoionisation and photoheating rates, relative to the ``P19''  model.
Thermal histories for each of the models are shown in Figure \ref{fig: temp at mean density}, where the thermal history for the ``Homog'' model is identical to the volume averaged thermal history in our fiducial patchy reionisation model. 
All simulations have the same box size and particle number as our fiducial simulation, yielding a dark matter particle mass of $M_{\rm dm}=5.37\,\times\,10^5\,h^{-1}\rm\,M_{\odot}$ and gas particle mass of $M_{\rm gas}=9.97\,\times\,10^4\,h^{-1}\rm\,M_{\odot}$.

\begin{figure*}
    \includegraphics[width = \linewidth]{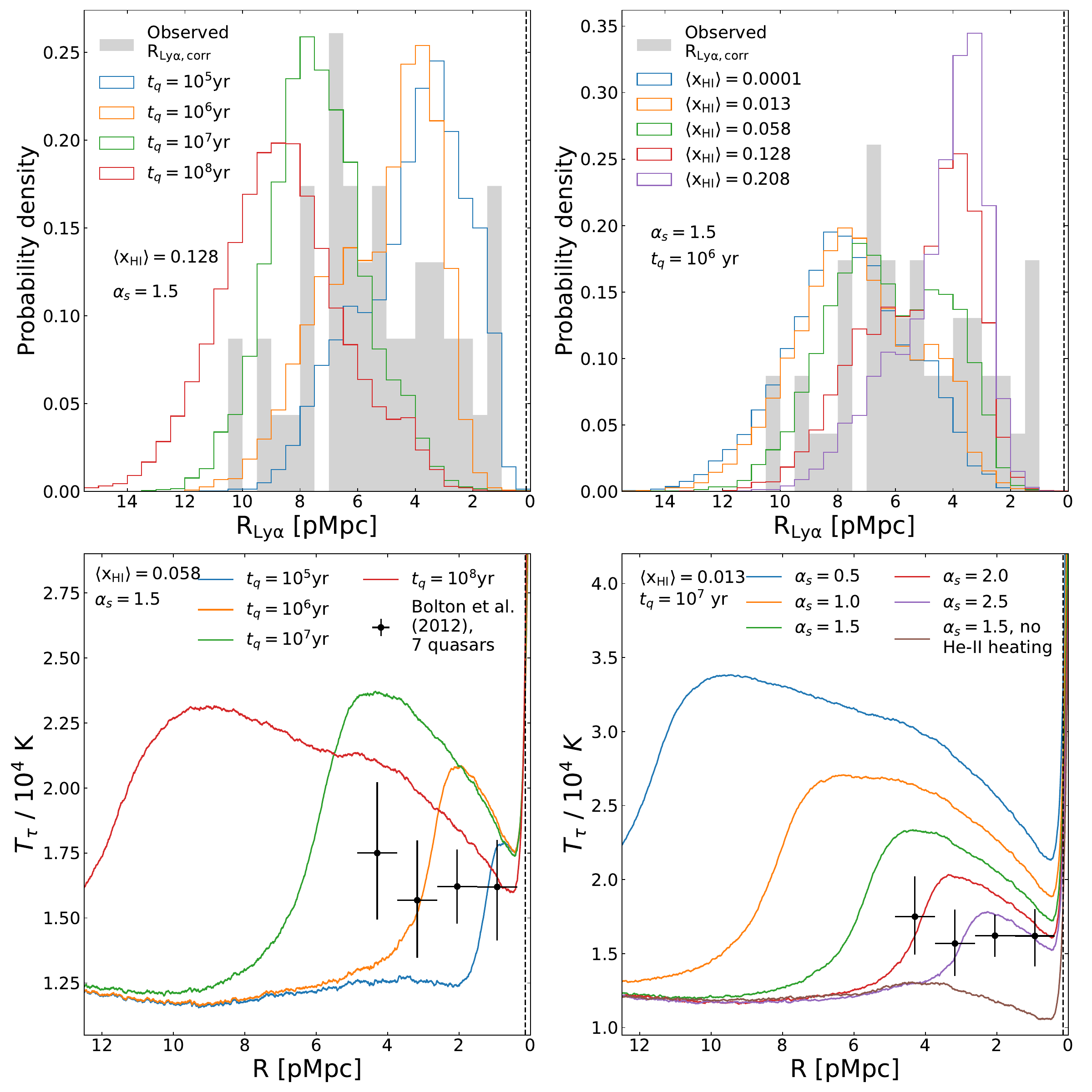}
    \vspace{-5mm}
    \caption{Top left: Histograms of simulated \Lya{} proximity zone sizes, $R_{\rm Ly\alpha}$, for a range of optically/UV bright quasar lifetimes between $t_{\rm q} = 10^5\rm\,yr$ and $10^8\rm\,yr$ assuming an initial volume averaged neutral hydrogen fraction \meanxHI{} = 0.128 and quasar EUV spectral index \alphas{} = 1.5.  For comparison, observed quasars at $5.3 \leq z \leq 7.0$ with absolute magnitudes $-28.5 \leq $ \magnitude{} $\leq -26.5$, corrected to \magnitude{} $= -27.67$ using equation (7) from \citet{Eilers17}, are shown by the grey filled histogram \citep{Carilli10, Reed15, Mazzucchelli17, Ishimoto20, Eilers21, Onorato26}. The dashed vertical black line in each panel is at $3~R_{\rm vir}$ for a halo of mass $10^{12}~{\rm M_{\odot}}$ at $z \ = \ 5.8$. Top right: As for the top left panel, but now for a range of initial volume averaged neutral hydrogen fractions \meanxHI{}, for a fixed EUV spectral index \alphas{} = 1.5 and a quasar lifetime of $t_{\rm q} = 10^6\rm\, yr$.  Bottom left: The median optical depth weighted gas temperature, $T_{\tau}$, against distance in proper Mpc from the quasar systemic redshift for different optically/UV bright quasar lifetimes assuming an initial volume averaged neutral hydrogen fraction \meanxHI{} = 0.058 and quasar EUV spectral index \alphas{} = 1.5.  For comparison, the temperature measurements for seven quasars analysed in \citet{Bolton12} are shown by the black points with error bars.  Bottom right: as for the bottom left panel, but now for models with different EUV spectral indices assuming \meanxHI{}=0.013 and a quasar lifetime of $t_{\rm q} = 10^7\rm\, yr$.  The solid brown curve shows a model where the \HeII{} photoheating by the quasar radiation field is minimised.}
 
    \label{fig: proximity zones hist}
\end{figure*}

\subsection{Modelling \Lya{} absorption in proximity zones} \label{subsec:dataset}

In order to create a set of simulated \Lya{} absorption spectra in quasar proximity zones for use in training and testing the neural network, we model the effect of the quasar radiation field in post-processing, using the 1D radiative transfer method described in \citet{Bolton07}.  We choose to run the 1D radiative transfer on our fiducial hydrodynamical simulation that incorporates patchy reionisation. We use this simulation for the training and validation of the model; the other simulations in Table~\ref{tab: Sherwood models} will be used later to test the neural network.

Each simulated quasar is placed in the centre of mass of a halo. These are identified using a friends-of-friends algorithm with linking length $0.2$ times the mean interparticle spacing.   We then extract $10^{4}$ unique skewers of length $20h^{-1}\rm\,cMpc$ through haloes with total masses in the range $10^{10.4} \leq {\rm M_h} / h^{-1}{\rm M_{\odot}} \leq 10^{12.0}$.  The most massive haloes in our simulation are usually at the centre of large ionised regions, as demonstrated in Figure \ref{fig:qso slice} \citep[see also][]{Lidz2007}.  We demonstrate later, however, that this choice will make little difference to our predictions \citep[see also][]{Keating2015}. In addition, we will mask out a region in our simulated spectra that is much larger than the halo virial radius of our largest halos (see Section \ref{sec:network}).   To explore changes in the IGM neutral fraction, we also sample five different redshift outputs from the fiducial simulation, from $z = 5.6$ to $z = 6.4$ in increments of 0.2 (see Table \ref{tab:sim redshifts}) and rescale proper densities by $(1+z)^{3}$ to the required redshift. Finally, because the quasar proximity zones we wish to simulate extend further than $20h^{-1}\rm\,cMpc$, we extend each halo skewer by splicing it with two more randomly selected skewers from the general IGM, accounting for any redshift evolution along the line of sight.  These are selected such that the initial gas peculiar velocity, normalised density and temperature are continuous. The final length of each line of sight is thus $100 h^{-1} $ cMpc.

Next we choose a representative systemic redshift and absolute magnitude for modelling the quasar radiation field, by matching one of the objects analysed by \citet{Bolton12} - J0002+2550 (hereafter referred to as J0002), at $z = 5.818$ \citep{Shen19} with absolute magnitude \magnitude{} = -27.67 \citep{Calverley11}.  This is one of the brighter observed quasars at $z\sim 6$ \citep[e.g.][]{Eilers17, Ishimoto20, Onorato26}.  In practice, however, this choice is not critical to our analysis, as we vary the initial IGM neutral fraction, extreme-UV (EUV) spectral index and quasar lifetime in our models to generate a wide range of quasar proximity zone sizes and gas temperatures. 

Throughout we assume a double power-law spectral energy distribution (SED) of the form
\begin{equation}
    L_{\nu} = \left\{
        \begin{array}{ll}
            \nu^{-0.61} & \quad ( 1050\, < \lambda \, / \, \text{\AA} < 1450 ), \\
            \nu^{-\alpha_{\rm s}} & \quad (\lambda \, / \, \text{\AA} < 1050 ).
        \end{array}
    \right.
    \label{eq:quasar luminosity}
\end{equation}
This is similar to the power law SED in \citet{Lusso15}, but here we also vary the EUV spectral index, \alphas{}, between 0.5 and 2.5 in increments of 0.5.  A harder EUV spectral index increases the total ionising photon output and the photo-heating rates (and hence gas temperatures) around the quasar. For our fiducial choice of \alphas{} = 1.5, for our assumed absolute magnitude this gives a hydrogen ionising photon emission rate of $\dot{N} \  = \ 3.4 \times 10^{57} \ \rm{s^{-1}}$.  We also assume a range of optically/UV bright quasar lifetimes, $t_{\rm q}$, sampled between $10^5$ and $10^8$ yr every $0.5$ dex assuming a ``light bulb" quasar emission model. We do not model more complicated light curves for this work \citep[e.g.][]{Davies2020, Satyavolu2023, Soltinsky23, Zhou24}, but our range of lifetimes has been selected to encompass the range of observed proximity zone sizes (see Figure~\ref{fig: proximity zones hist}) and we do not expect this choice will impact on gas temperatures recovered by our neural network.  Lastly, we also include simulated spectra that assume minimal \HeII{} photoheating by the quasar.  We achieve this by artificially setting all the intergalactic helium to be doubly ionised before the quasar turns on (in all our other models the helium is predominantly singly ionised). In this scenario there is no \HeII{} reionisation in the proximity region and the only \HeII{} photoheating arises from the photoionisation of \HeII{} produced by the recombination of \HeIII{}.  In total, we have $297,000$ quasar spectra in our simulated dataset.

A summary of the different quasar model input parameters is shown in Figure \ref{fig: proximity zones hist}. The top two panels show filled grey histograms of observed quasar proximity zone sizes, $R_{\rm Ly\alpha}$, at $5.3 \leq z \leq 7.0$ \citep{Carilli10,Reed15,Mazzucchelli17,Ishimoto20,Eilers21,Onorato26}, defined as the distance from the quasar systemic redshift where the \Lya{} transmission smoothed by a $20\,$\AA\ boxcar first falls below $0.1$ \citep{Fan06}.  These data have also been adjusted to $M_{1450} = -27.67$ using the proximity zone scaling relation given in equation 7 of \citet{Eilers17}.   The coloured lines show the equivalent histograms drawn from our simulations.  In the top left panel we vary the optically/UV bright quasar lifetime, $t_{\rm q}$, while holding the EUV spectral index ($\alpha_{\rm s}=1.5$) and initial neutral hydrogen fraction ($\langle x_{\rm HI}\rangle=0.128$) fixed. In the top right panel we instead vary the initial volume averaged IGM neutral hydrogen fraction, $\langle x_{\rm HI}\rangle$, and fix the EUV spectral index  ($\alpha_{\rm s}=1.5$) and quasar lifetime ($t_{\rm q}=10^{6}\rm\,yr$).  As previously noted, by varying these parameters we can obtain a selection of models that encompass the observed distribution of $R_{\rm Ly\alpha}$.

The lower two panels of Figure \ref{fig: proximity zones hist} instead show the median optical depth weighted temperature,\footnote{Note that throughout this work we follow \citet{Nasir24} by training on and predicting the \emph{optical depth weighted} gas temperature, $T_{\tau}$, and normalised gas density, $\Delta_{\tau}$, with our neural network to deal with the redshift space distortions that would otherwise complicate attempts to predict $T$ and $\Delta=\rho/\langle \rho \rangle$ in real space. A Gaussian line profile is assumed when computing the optical depth weighted quantities. For a simulated sightline divided into $N$ bins, the \Lya{} optical depth weighted value of a parameter $X$ at bin $i$ is given by $X_{\tau, i} = \sum_{j=1}^{N} X_j \tau_j \, / \, \sum_{j=1}^{N} \tau_j$, where $\tau_i = \sum_{j=1}^{N} \tau_j$. For further discussion of optical depth weighted quantities in this context, see section 3 of \citet{Schaye99}.}  $T_{\tau}$, obtained using a stack of $~\sim 10^{4}$ 1D radiative transfer models for each parameter variation.  These are compared to the proximity zone temperature obtained from the sample of 7 quasars in \citet{Bolton12}, shown by the black data points.  In the lower left panel we vary the quasar lifetime while holding the EUV spectral index ($\alpha_{\rm s}=1.5$) and neutral hydrogen fraction ($\langle x_{\rm HI}\rangle=0.058$) fixed, while in the lower right panel we vary the EUV spectral index while holding the quasar lifetime ($t_{\rm q}=10^{7}\rm\,yr$) and neutral fraction ($\langle x_{\rm HI} \rangle=0.013$) fixed.  Note that \Ttau{} increases towards the edge of the proximity zone where the gas has been ionised the most recently, and that higher gas temperatures are achieved for harder EUV indices.  Nearly all of this heating is due to \HeII{} reionisation in the vicinity of the quasar. This is evident from the brown curve in the lower right panel, where the \HeII{} photoheating in these models is minimised.   Once again, our model parameters are deliberately chosen to bracket the current observational constraints.   An example \Lya{} transmission spectrum, $F=e^{-\tau}$ where $\tau$ is the \Lya{} optical depth, constructed from one of our 1D radiative transfer models may be viewed in the upper panel of Figure~\ref{fig:example LoS}.


\section{Neural network} \label{sec:network}

\begin{figure}
    \centering
    \includegraphics[trim=0.3cm 14cm 0cm 1cm, clip, width=\linewidth]{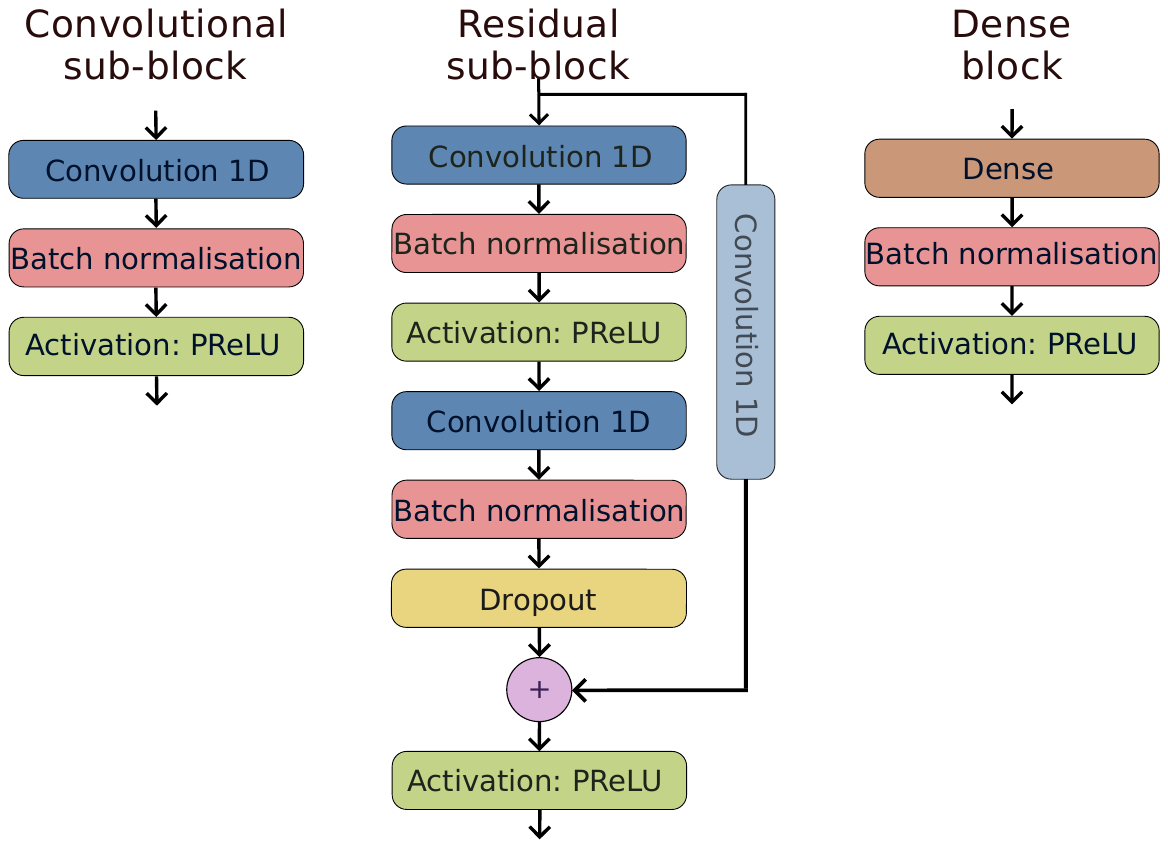}
    \caption{Diagrams of each of the sub-blocks used in our neural network, based on those used in \citet{Nasir24}. These sub-blocks are combined into the blocks shown in Figure~\ref{fig:full architecture}. Left: Convolutional sub-block: consisting of a 1D convolutional layer, batch normalisation and an activation function (in this case a Parametric Rectified Linear Unit (PReLU) function). Middle: Residual sub-block: this differs from the convolutional sub-block by learning the residual between the sub-block input and the transformed output. Right: Dense block: this is the last block in the network and connects all neurons in a layer with each neuron in the output. }
    \label{fig:network blocks} 
\end{figure}

\begin{figure*}
    \centering
    \includegraphics[trim=1.5cm 0.2cm 2.0cm 0.3cm, clip, width=0.5\linewidth, angle = 90]{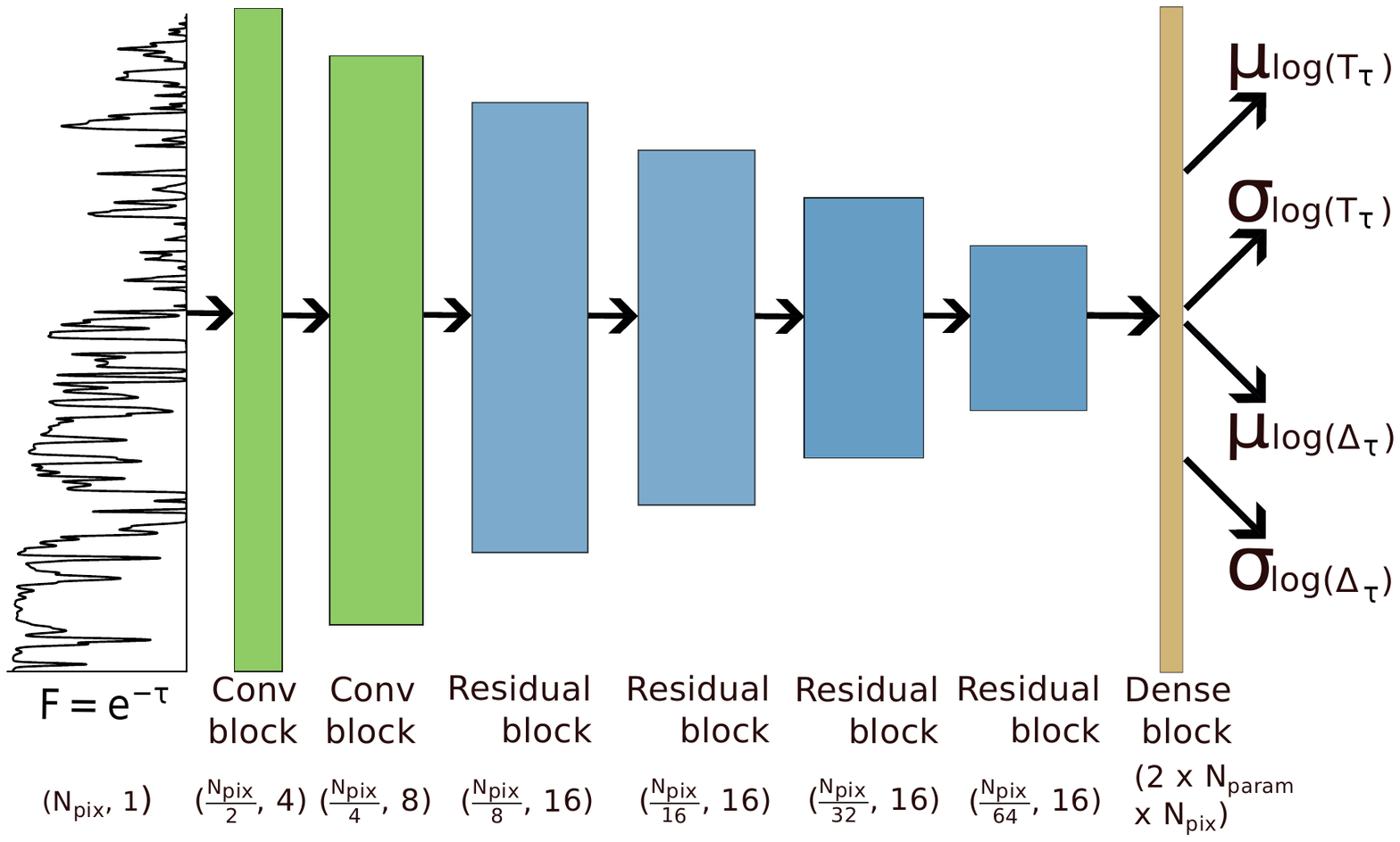}
    \caption{A schematic diagram of the full neural network used in this paper. The input data is the transmission $\rm{F = e^{- \tau}}$ for a given spectrum, with ${N_{\rm pix}}$ pixels. This is then processed through a neural network consisting of convolutional and residual blocks, each of which are composed of a number of the sub-blocks shown in Figure \ref{fig:network blocks}. The size of a tensor containing a single line of sight after the operation of each block is given as a guide below the figure. In each block, the size of the first dimension is shrunk by a factor of 2, either by a pooling operation (convolutional blocks), or a convolution with stride 2 (residual blocks). The size of the second dimension is dictated by the number of channels in the final layer in a block. After the convolutional and residual blocks the tensor is flattened to one dimension (without the loss of pixels). It then passes through a single dense block, returning the mean $\mu$ and standard deviation $\sigma$ for each parameter and for each pixel, corresponding to an output of size ${(2 \times N_{\rm param} \times N_{\rm pix})}$, where ${N_{\rm param}}$ is the number of parameters to be predicted.  }
    \label{fig:full architecture}
\end{figure*}

\begin{table}
    \centering
    \begin{tabular}{c|c}
    \hline
        Model hyperparameters & Value\\
        \hline
        Convolutional blocks & 2, 2\\
        Convolutional channels & 4, 8 \\
        Residual blocks & 4, 4, 4, 4 \\
        Residual channels & 16, 16, 16, 16\\
        Dropout rate & 0.2 \\
        Initial learning rate & 0.01 \\
        Batch size & 32 \\
        Max epochs & 75 \\
        \hline
    \end{tabular}
    \caption{List of hyperparameters used in training our network. The `convolutional blocks' and `residual blocks' rows list the number of of sub-blocks in each of the blocks. The `convolutional channels' and `residual channels' rows list the corresponding number of channels in each block (which remains the same throughout each block).
    A visual representation of the network is given in Figure \ref{fig:full architecture}.}
    \label{tab: hyperparameters table}
\end{table}

\begin{figure*}
    \includegraphics[width = \linewidth]{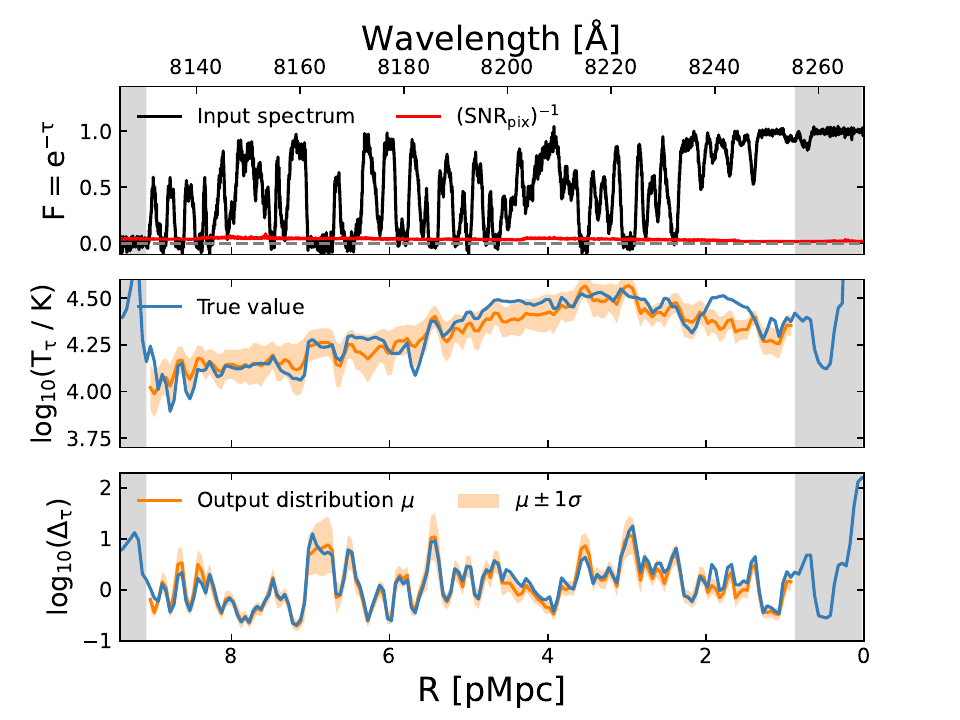}
    \vspace{-7mm}
         \caption{Top panel: An example simulated \Lya{} transmission spectrum against distance from the quasar systemic redshift. The spectrum has been resampled to a velocity resolution of $2.1 \, \rm{ km\,s^{-1}}$ and convolved with a Gaussian instrument profile with $\rm FWHM=6.7 \, km\,s^{-1}$, matching typical Keck/HIRES data.  Wavelength-dependent Gaussian distributed noise is then added to each pixel using the observed noise array from the J0002$+$2550 spectrum analysed in \citet{Bolton12}.  This is shown by the red curve, $\rm SNR_{\rm pix}^{-1}$, where $\rm SNR_{\rm pix}$ is the signal-to-noise per pixel.    The grey shaded region indicates the pixels that are masked in post processing (see text for details). Middle panel: The logarithm of the optical depth weighted temperature, $\log_{10}(T_{\tau} \, / \, \rm K)$.  The true optical depth weighted temperature in the model spectrum is shown by the blue solid curve and mean temperature predicted by the neural network is given by the orange solid curve.  The the orange shading shows the $1\sigma$ interval.  For presentation purposes the data have been rebinned to pixels of size $0.05\rm\, pMpc$. Bottom panel: as for the middle panel, but now for the logarithm of the optical depth weighted normalised density, \logDeltatau{}.}  
    \label{fig:example LoS}
\end{figure*}

In this work we will employ a deep learning model with the capability to make predictions with uncertainties for the optical depth weighted quantities \logTtau{} and \logDeltatau{} at each pixel of the input \Lya\ absorption spectrum. In this section we discuss the necessary pre-processing steps, along with the architecture of our deep learning model.

\subsection{Data pre-processing}

First, before training the neural network we remove 1 per cent of the total dataset (2874 lines of sight) for use as our final testing dataset.  We split the remaining 99 per cent into training and validation datasets with a 90-10 ratio split.  We tested the network performance with respect to the size of the training dataset to ensure that we have a large enough sample of data, finding (as discussed further in Appendix \ref{app: robustness tests section}) that we are not limited in performance by the size of the dataset, with a dataset with 10 or 50 per cent of the data used returning comparable results to the full dataset  We also tested train-validation splits of 80-20 and 70-30, finding no significant impact on performance.  We ensure that no lines of sight in the training dataset are used in the validation or testing sets, and vice versa, such that the realisations of the IGM in each dataset are independent.

We calculate the mean and standard deviation of each of the parameters to be predicted, \logDeltatau{} and \logTtau{}, from the training dataset. We then standardise each parameter individually by subtracting the mean and dividing by the standard deviation. We also tested the impact of using a min-max normalisation and interquartile range (IQR) scaling, finding that the large variation in a small proportion of extreme \logTtau{} values leads to poorer prediction of this parameter using min-max normalisation. There was not a significant difference in performance with the IQR scaling method of normalisation. The transmission is not scaled as it naturally varies between $0\lesssim F \lesssim 1$ when noise is included.

\subsection{Network architecture}

The neural network architecture used in this work takes inspiration from that used in \citet{Nasir24}, which also predicts physical parameters at high resolution from a \Lya{} transmission spectrum. The basic sub-blocks of the network are shown in Figure \ref{fig:network blocks}: convolutional, residual and dense (also known as a fully connected layer). These sub-blocks are then combined into larger blocks shown in Figure~\ref{fig:full architecture}.

The convolutional sub-block contains a one-dimensional convolution layer with a kernel size of 3 pixels, followed by batch normalisation, and an activation layer. The kernel size  is the same as that used in \citet{Nasir24}, who tested a range of kernel sizes. Batch normalisation is a standard technique used in machine learning to stabilise training by normalising inputs to successive layers throughout the network \citep{Ioffe15}.  The activation layer introduces non-linearity into the model, in this case by a transformation with a Parametric Rectified Linear Unit (PReLU) function.

The residual sub-block differs from the convolutional block in that the network learns the residual mapping between the sub-block input and output \citep{He16}. We also add dropout with probability $0.2$ to the residual sub-block,  between the final batch normalisation and activation, which aims to protect against overfitting to the training dataset \citep{Kim23}. Tests of the use of dropout in the convolutional or dense blocks yielded no improvement. The dense block connects all neurons in its input with each neuron in its output, and follows the flattening of the previous tensors. As the final layer of the network, this layer sets the number of pixels output by the model. 

Each block shown in Figure \ref{fig:full architecture} is composed of multiple smaller convolutional or residual sub-blocks shown in Figure \ref{fig:network blocks} (with a list of blocks, showing the number of sub-blocks in each given, in Table \ref{tab: hyperparameters table}). A line of sight composed of ${N_{\rm pix}}$ pixels is processed through each block in turn. In each of the convolutional blocks, a maximum pooling layer is applied, while in each residual block the spatial size is halved using a convolutional layer with stride 2. These each reduce the spatial dimensions of the input to allow larger-scale features to be investigated with the same convolution kernel in subsequent layers. 

A basic hyperparameter optimisation via grid search was applied (testing the number of blocks and sub-blocks, and the numbers of channels in each), with the hyperparameters used throughout given in Table \ref{tab: hyperparameters table}. The initial learning rate is set to decrease by a factor 5 (down to a minimum learning rate of $1.6 \times 10^{-5}$) when the validation loss does not decrease for 5 epochs. Likewise, the model stops training before the maximum number of epochs if there is no improvement to the validation loss for 15 epochs.

For our model we predict both the mean $\mu$ and standard deviation $\sigma$ of \logDeltatau{} and \logTtau{}, at the same pixel resolution as the input data. Tests of predicting each of \logTtau{} and \logDeltatau{} separately did not yield a significant difference.  Our training metric is the batch-averaged negative logarithm of the Gaussian likelihood,
\begin{equation}
    -\ln \mathcal{L} = \frac{1}{N} \sum_i^N \left[ \frac{(y_i - \mu_i)^2} {2\sigma_i^2} + \ln\sigma_i + \frac{1}{2}\ln(2\pi) \right],
\end{equation}
where $y_i$ is the true value and $\mu_i$ and $\sigma_i$ are the predicted mean and standard deviation of each of the output quantities, \logTtau{} and \logDeltatau{}, simultaneously and $N$ is the batch size. 
Minimising this metric aims to optimise both the mean and standard deviation output, assuming a Gaussian distribution of data. 

\subsection{Model recovery along an example line of sight} 
\label{subsec:example recovery}
We demonstrate the performance of the neural network by comparing the predictions of \logTtau{} and \logDeltatau{} made from an example simulated transmission spectrum to the true underlying parameters within the proximity zone of the quasar. We match all simulated spectra to observations from the Keck-HIRES spectrograph by resampling the spectra and physical parameters to a pixel size of $dv = 2.1~ \kms{}$, and convolving with a Gaussian profile with ${\rm FWHM} = 6.7~\kms{}$  \citep{Vogt94}.   Figure \ref{fig:example LoS} shows an example of a predicted line of sight, with added noise from random sampling of a Gaussian distribution with mean 0 and a standard deviation corresponding to $\rm (SNR)^{-1}$ for the noise array of the J0002$+$2550 spectrum analysed in \citet{Bolton12}.  Note the same noise is used in the training dataset for this test (we discuss varying the noise further in Section \ref{subsec: noise results}).

There is good agreement between the true simulation output values of each of \logTtau{} and \logDeltatau{}, and the orange shaded region showing $\mu \pm 1 \sigma$, as predicted by the network, within the unmasked regions. The value of $\sigma$ is calculated for each pixel, and the median value of $\sigma_{\log_{10}(T_{\tau})}$ across 2874 lines of sight is $0.10$ - this is comparable to the 68 per cent confidence interval on a single temperature measurement from a proximity zone spectrum in \citet{Bolton12}. In post processing our predictions, we ignore pixels within regions (indicated by the grey shading), which fall under one of the following three criteria: after the transmission, smoothed by a $20\,$\AA\ boxcar, first drops below 0.1 (according to the standard proximity zone definition \citealt{Fan06}); where the smoothed transmission is above 0.95; and within 0.1 pMpc of the quasar. The first two of these conditions ignore regions with either saturated absorption or transmission, which hinders recovery. The third ignores pixels close to the quasar host halo environment (0.1 pMpc is much larger than the virial radius of a  $10^{12}~\rm{M_{\odot}}$ halo at $z = 5.8$). This choice also excludes gas that may be affected by AGN feedback processes \citep[e.g.][]{Barai18}.  The same method could also be applied to the regions surrounding metal lines in observed spectra, providing a simple way to mitigate their effect.  We additionally examine parameter recovery as a function of distance from the quasar in Appendix \ref{app: radial recovery}.  While the precision of the parameter recovery is reduced within $\lesssim 0.5 \rm \,pMpc$ of the quasar, the accuracy of the recovery remains acceptable.


\section{Observational systematic uncertainties} \label{sec:systematics}

\begin{figure*}
    \includegraphics[trim=0cm 0cm 0cm 0cm, clip, width = \linewidth]{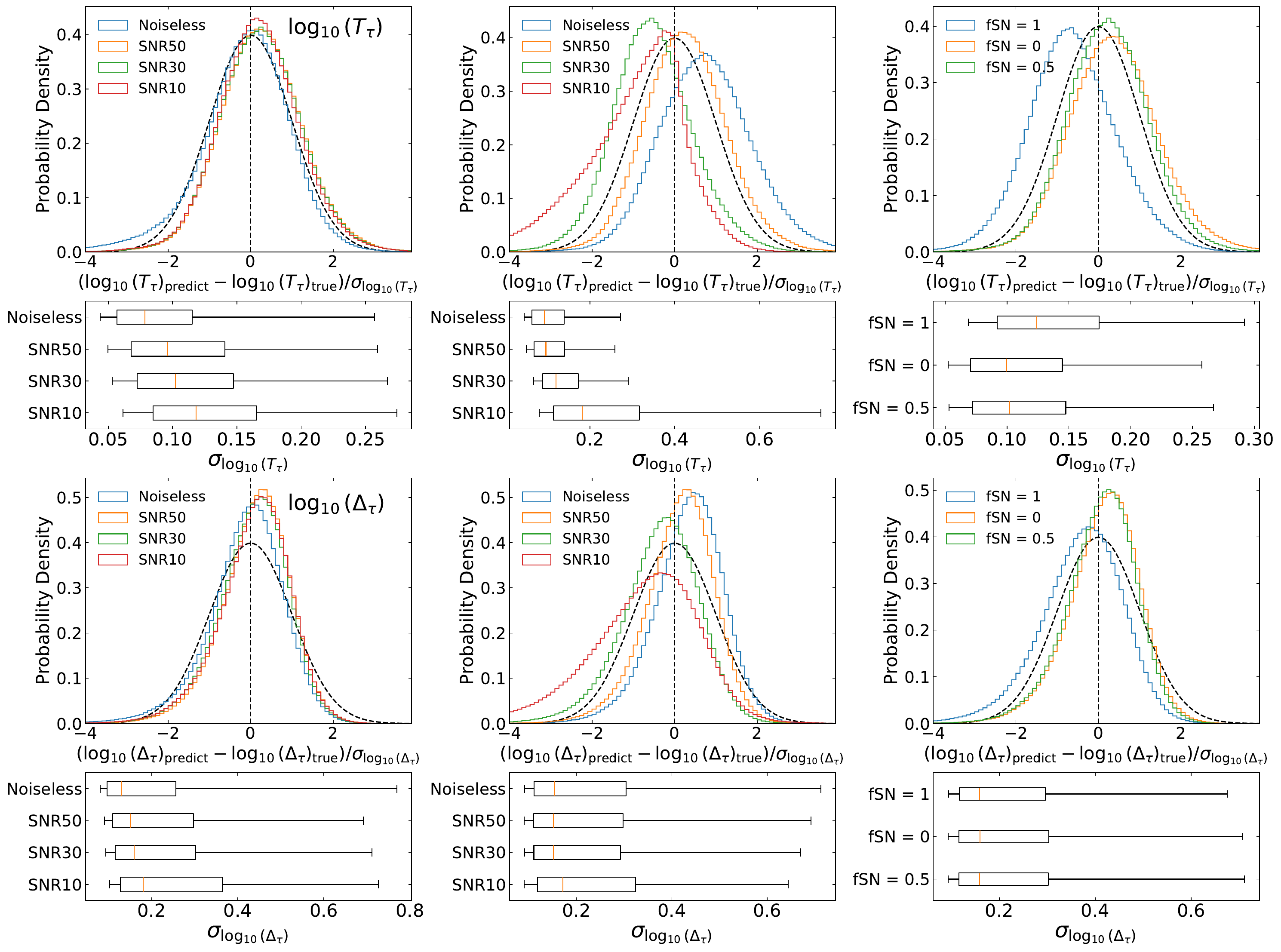}
    \vspace{-5mm}
    \caption{Tests of the effect of different signal-to-noise models on the field-level recovery when applying our neural network to simulated \Lya{} absorption spectra in quasar proximity zones. The histograms show the difference between the mean predicted field value, $\mu$, and the true value for every unmasked pixel, $\mu_{\rm true}$, in the prediction dataset, divided by the standard deviation, $\sigma$, returned for each unmasked pixel.  A unit Gaussian is shown by the black dashed curve in each panel.  The box-whisker plots show the absolute value of the standard deviation in each pixel with the 68 and 95 per cent interval, and the vertical orange line indicates the median.   Left column : the effect on the predicted values of \logTtau{} (top) and \logDeltatau{} (bottom) when predicting and training on noiseless data (blue curve) or for Gaussian distributed noise with a signal to noise ratio per FWHM resolution element (SNR) of either 50, 30 or 10 and $f_{\rm SN}=0.5$ (see text for details).  Middle column: as for the left column, but now the neural network is always trained on spectra with SNR = 50 and $f_{\rm SN}=0.5$.  Note the SNR = 50 histogram (orange curve) is the same as the orange histogram in the left column. 
    Right column: recovery when training the neural network using spectra with SNR = 30 and $f_{\rm SN}$ = 0.5 (green curve, identical to the green curve in the left column), and then using these model weights to obtain field-level predictions for models with SNR = 30 and $f_{\rm SN}$ = 1 or 0.}
    \label{fig: all noise tests}
\end{figure*}

We now turn to investigate the performance of the neural network when confronted with a range of systematic uncertainties.    Any observed quasar spectrum will contain a number of effects that will complicate the relationship between the \Lya{} transmission and underlying physical gas properties.  The effects we consider in detail here are the signal-to-noise of the data, continuum placement, and variations in the spectral resolution. 

Throughout this section, we shall quantify the performance of the neural network using histograms of the difference between the mean predicted field value, $\mu$, and the true value for every unmasked pixel, $y_{\rm true}$, in the prediction dataset, divided by the standard deviation, $\sigma$, returned for each unmasked pixel.  We consider the logarithm of the optical depth weighted gas temperature, \logTtau{}, and normalised gas density, \logDeltatau{}.  An accurate, unbiased prediction will have at least 68 per cent of predicted points within $-1 \leq (\mu - y_{\rm true})/\sigma \leq 1$ with a peak at $(\mu - y_{\rm true})/\sigma = 0$.

\subsection{Signal-to-noise ratio} \label{subsec: noise results}

We first consider simple Gaussian noise models with constant signal-to-noise ratios (SNRs) of $\rm SNR=50,\,30$ and $10$ to evaluate the performance of the neural network.   For simplicity we assume here that the SNR is independent of wavelength, but we have also tested wavelength dependent noise (see Figure~\ref{fig:example LoS}) as well as correlated noise\footnote{Observed quasar spectra can also have noise that is correlated across pixels. We have tested the effect of correlating noise over pixels using a convolution, finding that when noise in both the training and test data is correlated, the accuracy of the parameter recovery by the neural network is not impacted.  It is only if the noise properties in the training and test data are inconsistent that the recovery becomes biased.} and find very similar results to those reported here.  Furthermore, we consider a simple two component noise model where randomly drawn Gaussian noise is weighted at each pixel by a flux dependent term, $(1-f_{\rm SN}) \ F(\rm{SNR})^{-1}$, and flux independent term $f_{\rm SN}(\rm{SNR})^{-1}$, added in quadrature. Here SNR is the signal-to-noise per FWHM resolution element with $\rm FWHM=6.7\rm\, km\, s^{-1}$, $f_{\rm SN}$ is a constant that corresponds to the fraction of the noise that is independent of the flux, and $F$ is the \Lya{} transmission. This approach mimics the combination of flux-dependent photon noise and flux-independent read noise.  

The left column of Figure~\ref{fig: all noise tests} shows the neural network recovery of \logTtau{} (top row) and \logDeltatau{} (bottom row) from simulated \Lya{} absorption spectra using models that have been trained on data constructed with \emph{the same noise model}.  For comparison, the results from noiseless data are shown by the blue curve. The accuracy of the true parameter value recovery is generally excellent, as can be assessed by visual comparison to the unit Gaussian shown by the black dashed curve in each panel.  The 68 and 95 per cent intervals on the absolute value of the standard deviations returned by the network are shown by the box-whisker plots; we find precision increases as the signal-to-noise ratio increases.

For comparison, in the middle column of Figure \ref{fig: all noise tests} we show the recovery from \Lya{} spectra using the model weights from a training dataset with $\rm SNR=50$.  While the orange curves for the $\rm SNR=50$ recovery remain identical to those in the left column, the accuracy of the parameter recovery for the other models is generally poorer and there is a systematic bias from the true values.  This is especially the case for the recovery of \logTtau{}, which we find is more sensitive to the signal-to-noise than \logDeltatau{}.  The absolute value of the predicted errors are also larger, particularly in the $\rm SNR=10$ case where the precision for the \logTtau{} is reduced by approximately a factor of . 

Finally, in the right column of Figure \ref{fig: all noise tests} we test the two component noise model.   We do this by training the network with a noise model with $\rm SNR = 30$ and $f_{\rm SN}$ = 0.5, and then predict on \Lya{} spectra using this model (green curves) and for a noise model with the same SNR but with $f_{\rm SN}$ = 0 (orange curves) or 1 (blue curves, the flux independent case).  As before, we again observe a bias in the recovery of \logTtau{} if the incorrect noise model is used in the training dataset.  

These tests highlight that for accurate recovery of the gas temperatures it is critical to use an appropriate noise model in the training data set, and that the precision improves with increased signal-to-noise.  However, if the correct noise model is used the field-level recovery of the gas temperature and density is excellent.

\subsection{Continuum placement} \label{subsec: continuum}

\begin{figure}
    \centering
    \includegraphics[trim=0.2cm 0cm 0cm 0cm, clip, width=\linewidth]{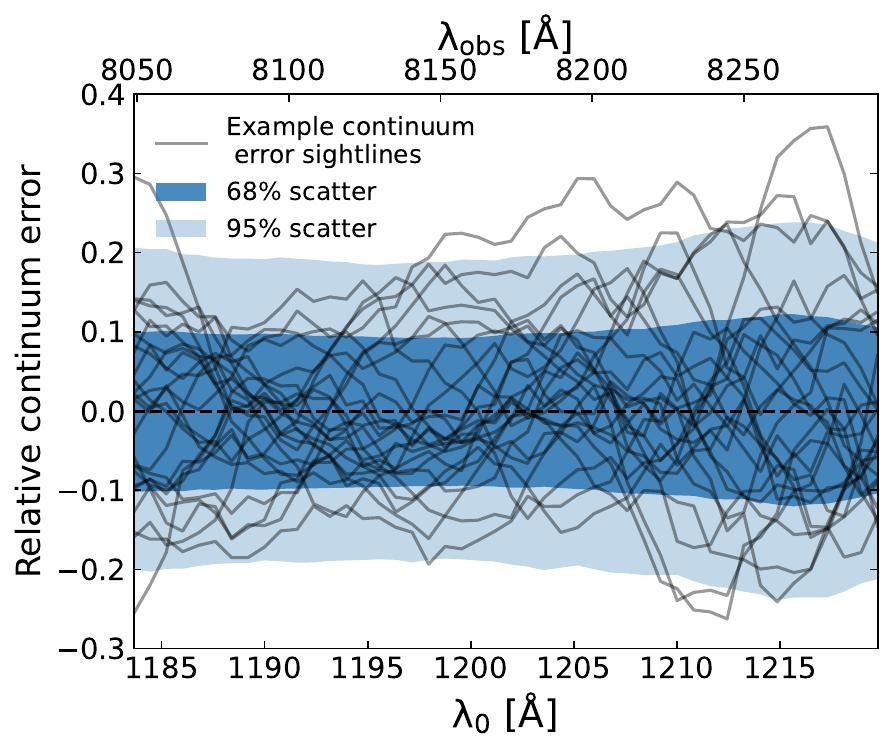}
    \vspace{-7mm}
    \caption{The relative continuum placement error against rest-frame wavelength, $\delta C(\lambda) = (F_{\rm true}-F_{\rm pred})/F_{\rm pred}$, calculated from the PCA-based continuum fitting procedure described by \citet{Davies18}.  The grey curves show the relative error for 25 randomly drawn spectra, while the shaded regions show the distribution bounding of 68 per cent and 95 per cent of the total sample of $10^{4}$ spectra.} 
    \label{fig:continuum error examples}
\end{figure}

\begin{figure*}
    \includegraphics[trim=0cm 0cm 0cm 0cm, clip, width = \linewidth]{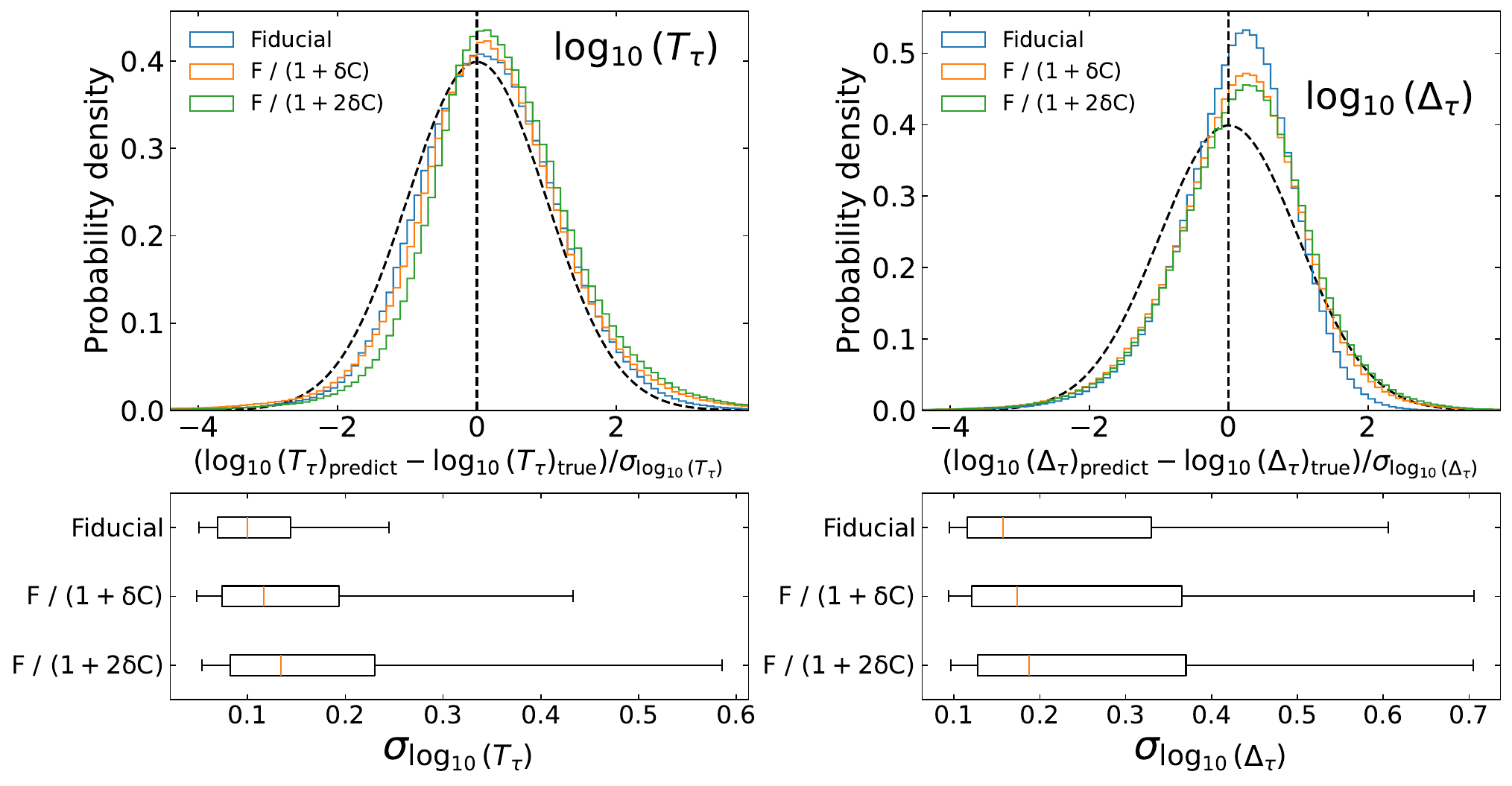}
    \vspace{-7mm}
    \caption{Test of the effect of continuum placement uncertainties on the field-level recovery of the gas temperature (left panel) and normalised gas density (right panel) from \Lya{} absorption in quasar proximity zones. The results are presented in the same style as Figure \ref{fig: all noise tests}.  The blue curves show the results for perfect knowledge of the continuum, whereas the orange curves show results where a wavelength dependent continuum placement uncertainty, $\delta C(\lambda)$, based on the results of \citet{Davies18} is introduced (see Figure~\ref{fig:continuum error examples}).  The green curves show the results obtained when doubling $\delta C$. }
    \label{fig:continuum error hist}
\end{figure*}

The effect of continuum placement on the gas temperature recovery from quasar proximity zones was investigated in \citet{Bolton12}. They used blind normalisation trials, where simulated spectra were continuum fitted by hand, analysed, and then compared to temperature measurements from the same spectra using the true continuum. They found that continuum fitting errors introduced only a small bias, $\sim 0.02$ dex, to their temperature measurements.  A brief investigation on the effect of continuum errors in the context of predictions from a neural network was performed in \citet{Chen23} (by adding a continuum error linearly dependent on distance).  They also concluded that temperature predictions should not be significantly impacted. 

Here we test the effect continuum placement using results obtained from the continuum fitting method developed by \citet{Davies18}. These authors used quasar spectra with redshifts in the range $2.1 \lesssim z \lesssim 2.5$ from the SDSS/BOSS survey to develop a PCA-based model to predict the quasar continuum blueward of $\rm \lambda_{rest} = 1280$\AA\ using the spectrum redward of this wavelength. They then computed the relative continuum error, $\delta C(\lambda) = (F_{\rm{true}} - F_{\rm{pred}}) / F_{\rm{pred}}$, for each spectrum in their training dataset.
Examples of $\delta C$ and the scatter expected for a sample of $10^{4}$ quasar spectra is shown in Figure \ref{fig:continuum error examples}.

To make our prediction dataset we randomly select an instance of $\delta C$ for each simulated line of sight. We then use $\delta C$ to scale the transmission such that $F'(\lambda) = F(\lambda) / [1 \ + \ \delta C(\lambda)]$. For each random selection we reject any obvious instances of overfitting by removing spectra where $F'(\lambda) > 1.05$ over a continuous region of $ \ > 42$ \kms{} (20 pixels).  Next, we use a model trained and validated on data \emph{using the true, unmodified continuum} and test the recovery of \logTtau{} and \logDeltatau{} for lines of sight using $F'(\lambda)$.  We also consider the effect of scaling by twice the relative continuum error $2 \delta C$ using the same approach.   

The results are displayed in Figure \ref{fig:continuum error hist} for the gas temperature (left panel) and normalised gas density (right panel).  
There is a small bias in \logTtau{} when the continuum placement error is introduced, but overall the accuracy of the recovery remains excellent relative to the case with no change in the continuum (blue curves).  The precision of the recovery is slightly lowered, however, as evidenced by the broadening of the absolute error in the box-whisker plots as the continuum error is increased.  Overall, these results are consistent with \citet{Bolton12} and \citet{Chen23}, and reflect the larger scales over which continuum varies relative to the scale of the thermal broadening kernel.

\subsection{Spectral resolution} \label{subsec: spectral resolution}

\begin{figure*}
    \includegraphics[trim=0cm 0cm 0cm 0cm, clip, width = \linewidth]{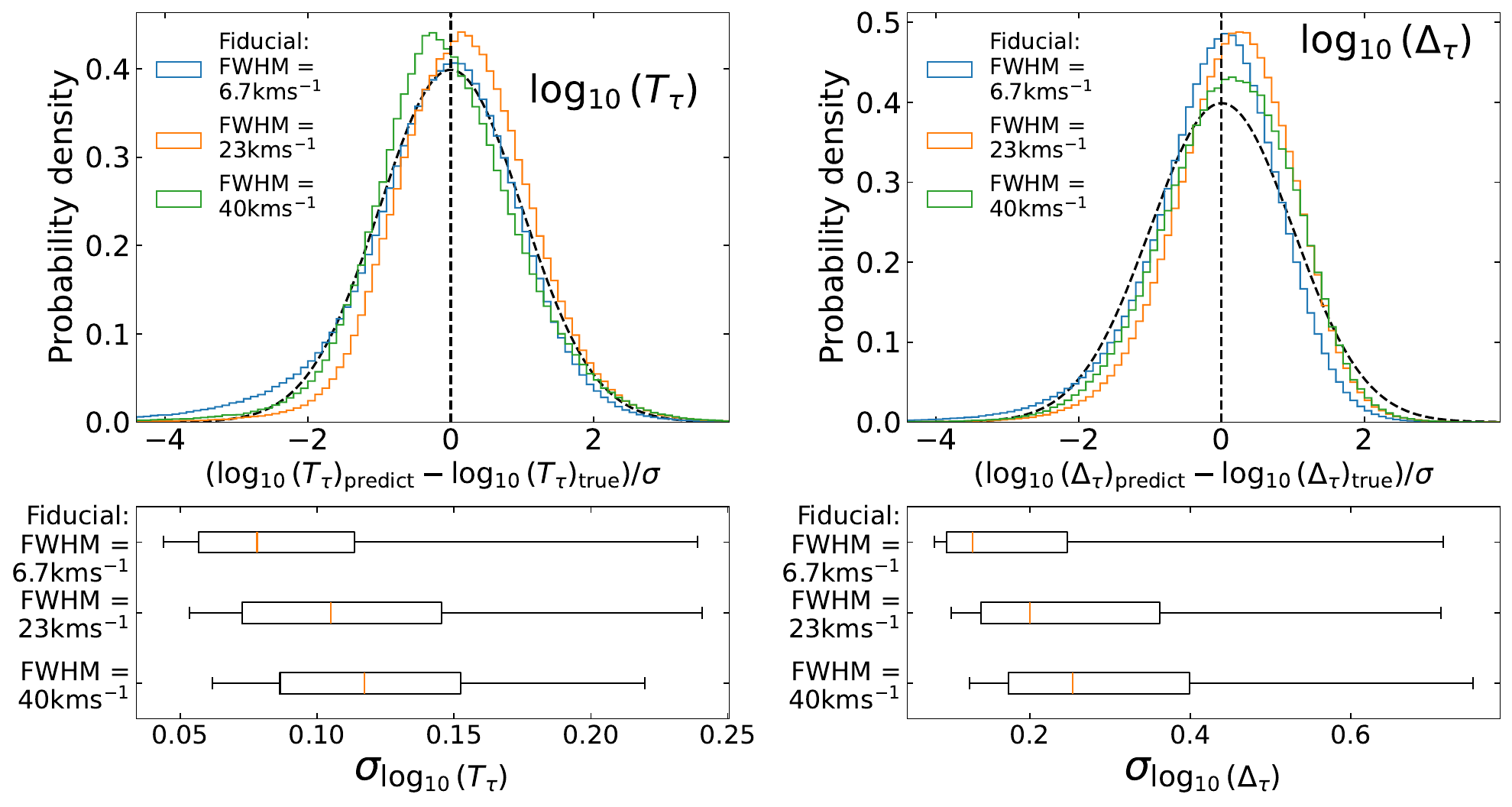}
    \vspace{-7mm}
    \caption{Test of the effect of spectral resolution on recovery of the gas temperature (left panel) and normalised gas density (right panel) from \Lya{} absorption in quasar proximity zones. The results are presented in the same style as Figure \ref{fig: all noise tests}.  The blue curves are for the fiducial spectral resolution used throughout this paper, FWHM = 6.7 \kms{}, corresponding to the HIRES spectrograph. This is compared to a dataset with FWHM = 23 \kms{}, corresponding to the X-Shooter spectrograph, and FWHM = 40 \kms{}, corresponding to the WEAVE spectrograph.  Note that for each prediction the spectral resolution of the training, validation and prediction datasets are kept the same.}
    \label{fig: resolution test}
\end{figure*}

\begin{figure*}
    \includegraphics[width = \linewidth]{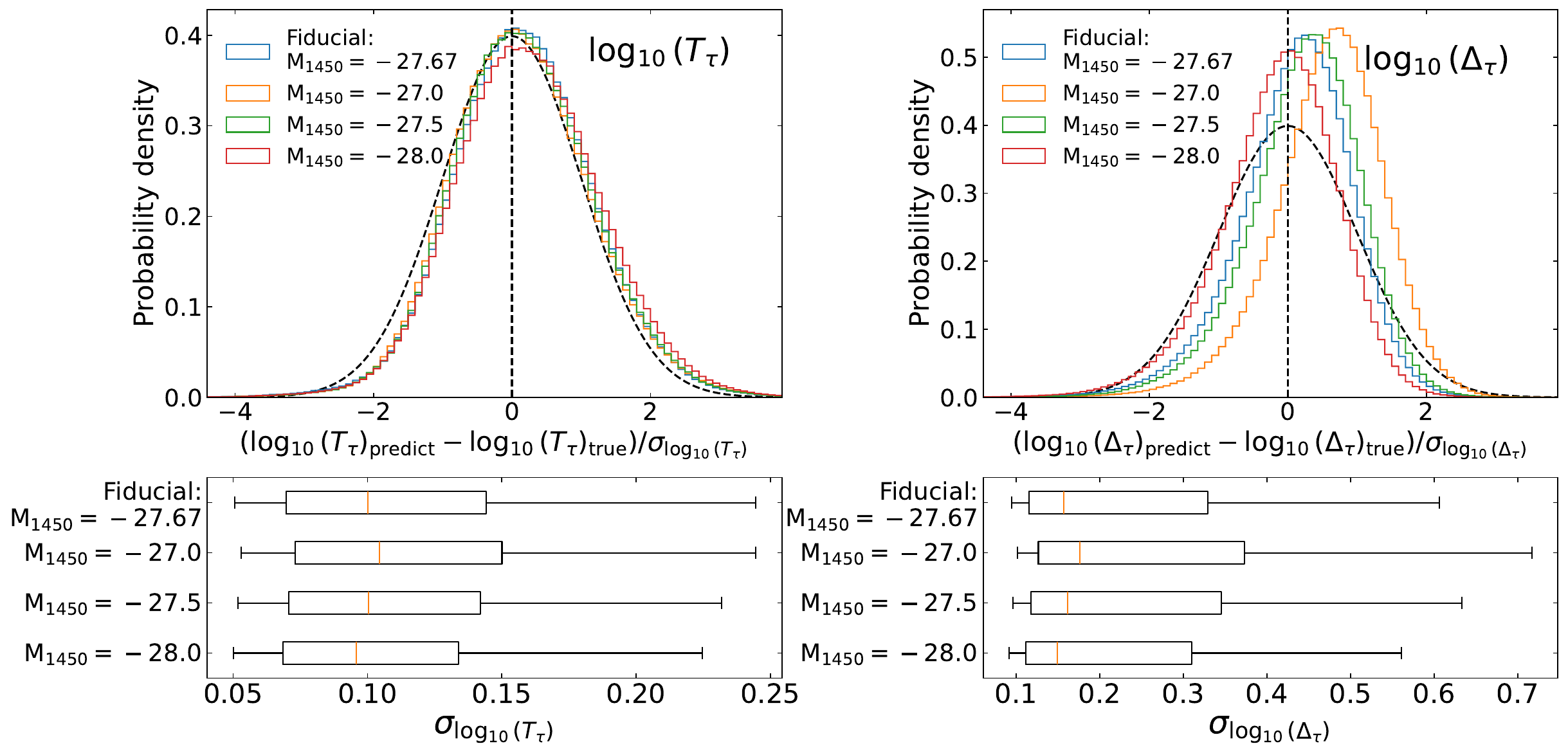}
    \vspace{-0.7cm}
    \caption{Test of the uncertainty in quasar absolute quasar magnitude, \magnitude{}, on the recovery of gas temperature (left) and normalised density (right). The results are presented in the same style as Figure \ref{fig: all noise tests}. The blue curves show recovery using the fiducial quasar magnitude, which was used to make the training and validation datasets for each of the remaining quasar magnitudes, \magnitude{} $\, = \, -27.0, -27.5$ and $-28.0$ (orange, green and red curves respectively).}
    \label{fig: magnitude tests}
\end{figure*}

\begin{figure*}
    \includegraphics[trim=0cm 0cm 0cm 0cm, clip, width = \linewidth]{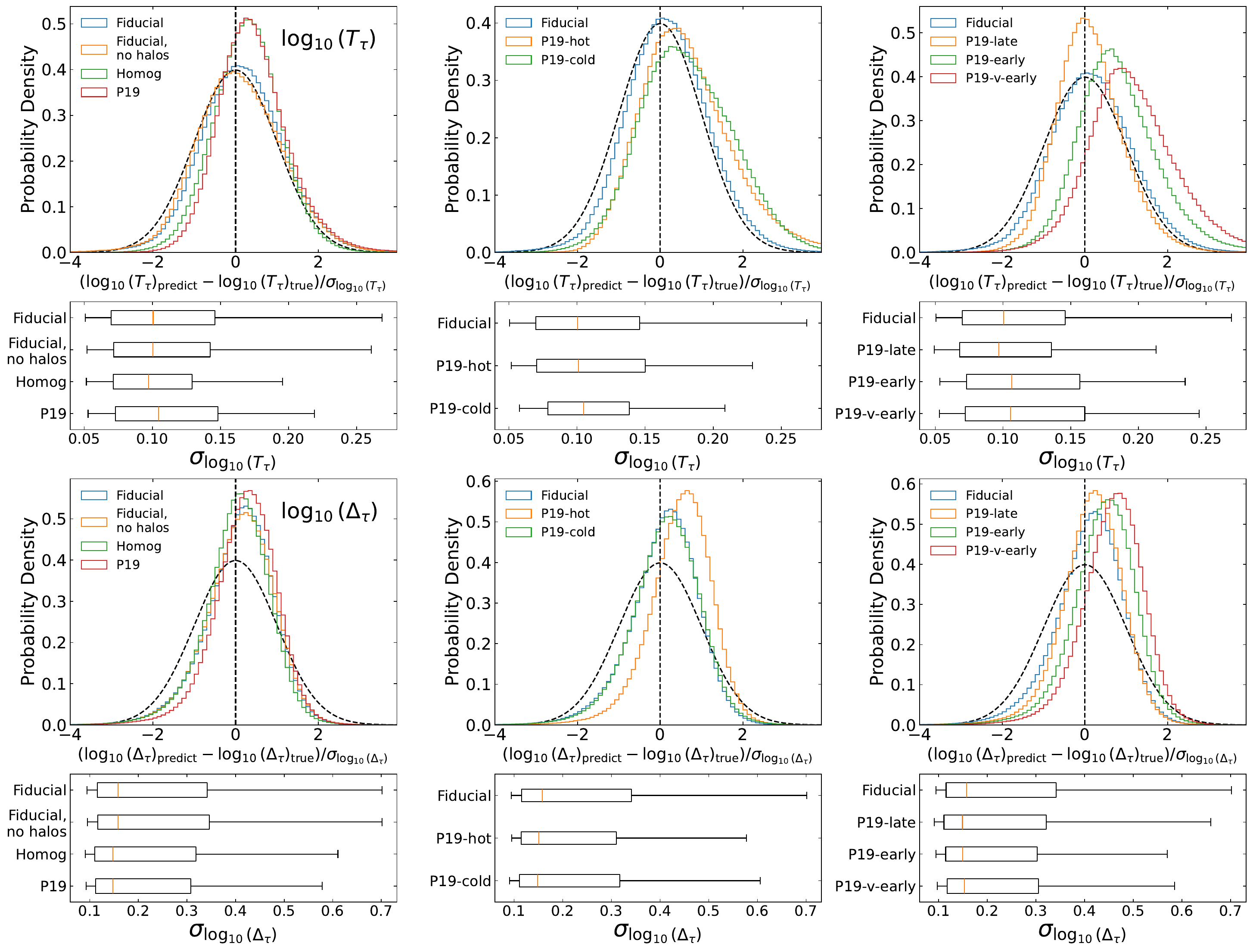}
    \vspace{-6mm}
    \caption{Tests of the effect of modelling assumptions on recovery of the gas temperature (upper panels) and normalised gas density (lower panels) by the neural network.  The results are presented in the same style as Figure \ref{fig: all noise tests}. Left column: the effect of random quasar placement (orange curves)  and the effect of a spatially uniform UV background for two different models (green and red curves, see text for details). Middle column: the effect of changing the Jeans smoothing scale by varying the gas temperature to be hotter (orange curves) or colder (green curves).  Right column: the effect of changing the Jeans smoothing scale by varying the redshift at which the IGM is reionised.} 
    \label{fig: Sherwood homog tests}
\end{figure*}

Precise IGM temperature measurements typically require data with a spectral resolution that resolves the thermal broadening kernel; \Lya{} absorbers have Doppler widths $b=12.9\rm\,km\,s^{-1}(T/10^{4}\rm\,K)^{1/2}$.  For this reason, our fiducial dataset is resampled to the resolution of the Keck/HIRES spectrograph with FWHM =  6.7 \kms{} (R $\sim$ 40,000). We also test the recovery of the gas temperature and normalised density from \Lya{} absorption spectra at lower resolution.  In this case we consider two additional models where we use the resolution of the X-Shooter spectrograph on the VLT, with FWHM  $\simeq 23$ \kms{} \citep{DOdorico23}, and the WEAVE spectrograph on the William Hershel telescope with ${\rm FWHM}\simeq 40$ \kms{} \citep{Jin24}.

The results in Figure \ref{fig: resolution test}, trained and tested on models with no added noise, demonstrate the temperature and normalised density can still be recovered accurately from lower resolution data, but the precision of the recovered temperatures is a factor of 1.35 and 1.50 lower for FWHM = 23 \kms{} and FWHM = 40 \kms{}, respectively.  However, $R\sim 40\,000$ spectra are expensive to obtain for even the brightest quasars at $z\sim 6$.  This suggests that using lower resolution spectra of quasar proximity zones from, e.g., the XQR-30 survey \citep{DOdorico23} could still be of value for IGM temperature measurements at $z\gtrsim 6$. Importantly, however, the neural network training must be at a similar resolution as the observational data.\footnote{The spectral resolution can be uncertain at the level of $\sim 10$ per cent for an instrument such as Keck/HIRES. We also tested for this possibility using a test dataset with a 10 per cent change in resolution from that used in a training dataset using ${\rm FWHM} =6.7\rm\,km\,s^{-1}$.  We observed no appreciable difference in the parameter recovery with this dataset compared to the case where the resolution is exactly matched in the test and training datasets.  However, a resolution change of 50 per cent does introduce a small bias to the parameter predictions. }


\section{Modelling assumptions in the training set} \label{sec:model tests}

It is well established that the results of machine learning models are highly dependent on the training data set used \citep[for examples in the application of machine learning to study reionisation and large-scale structure, see e.g.][]{Zhou22, Bayer25, Solt26}.  The predictions made throughout this work are therefore model dependent, and the use of training data from simulations with different underlying assumptions may affect inferences \citep[for example, see section 4 of][]{Nasir24}. Another important modelling consideration is whether the mass resolution of our simulations is sufficient for model convergence.  This was already tested by \citet{Bolton10}, who found good convergence on the \Lya\ absorption in proximity zones using simulated spectra constructed from hydrodynamical simulations with the same mass resolution used in this work.

With these issues in mind, we now investigate the efficacy of our neural network when tested with spectra constructed with slightly different underlying physical or modelling assumptions to those used in our fiducial training dataset. Here we investigate variations in the assumed absolute quasar magnitude, the effect of halo environment and the impact of patchy reionisation and Jeans smoothing on the recovery of gas temperatures and densities.  The recovery of the temperature and density from our models when the initial volume averaged neutral hydrogen fraction, \meanxHI{}, the quasar EUV spectral index, \alphas{}, and optically bright lifetime, $t_{\rm q}$, are varied are discussed further in Appendix \ref{app: recovery by training param}; these are generally recovered well by the neural network.

\subsection{Quasar absolute magnitude}

First, we consider how a difference between the absolute magnitude of the quasar -- and hence the level of ionisation in the proximity zone -- in the training dataset and test dataset may introduce a systematic bias to our temperature and density predictions. A more luminous quasar will increase the photoionisation rate in the surrounding IGM and will lead to measurable changes in the \Lya\ transmission.   Ignoring this could therefore impact the ability of the neural network to be generalised for field-level prediction on observational spectra obtained from quasars with different intrinsic luminosities. 

We use our fiducial training and validation dataset (\magnitude{} $= -27.67$) to test the recovery of temperature and normalised density when presented with simulated spectra with different absolute magnitudes, \magnitude{} $=\ -27.0, \, -27.5$ and $-28.0$ respectively. Figure \ref{fig: magnitude tests} shows that the temperature recovery for each of these is not significantly affected by the change in absolute magnitude.  However, there is a bias in the recovery of normalised density, with an over prediction for quasars fainter than assumed in the training dataset (i.e. with correspondingly lower photoionisation rates). This suggests a need for training on simulated spectra with a wider range of magnitudes in order to make a generalisable model that can accurately predict normalised densities in proximity zones.

\subsection{Quasar host haloes and patchy reionisation}

In Section \ref{subsec:dataset} it was noted that the choice of halo used to place the simulated quasars in should not have a significant effect on the gas temperature recovery with our neural network.  This is primarily because the typical size of quasar proximity zones (a few proper Mpc, see Figure~\ref{fig: proximity zones hist}) significantly exceeds the virial radius of plausible host haloes at $z\simeq 6$ \citep[see also][]{Keating2015}.  A similar result was also noted by \citet{Chen23}, where the effect of varying halo mass on their neural network temperature predictions had no significant effect. Here we test this in a slightly different way by applying our neural network to spectra created with our fiducial model, but with the quasar sight-lines starting at \emph{random positions in the IGM}, rather than the centre of massive halos.  The results are shown by the orange curves in the left column of Figure \ref{fig: Sherwood homog tests}. There is very little difference in the distribution of the recovered gas temperature and normalised density relative to our fiducial model (blue curves), consistent with earlier work.   

In the left panel of Figure \ref{fig: Sherwood homog tests} we also test the performance of the neural network (which has been trained on a patchy reionisation model) on proximity zone spectra constructed using hydrodynamical simulations with a homogeneous UV background.  For this purpose we use two of the additional models listed in Table~\ref{tab: Sherwood models}; the Homog model (green curves) which has a redshift evolution for the volume weighted neutral hydrogen fraction and gas temperature that is deliberately matched to the fiducial model, and the P19 model (red curves) which uses the synthesis UV background model from \citet{Puchwein19}.  The parameter recovery is generally good, although each of these models does exhibit a small bias of $\sim 0.25\sigma$ in the temperature and normalised density recovery. This nevertheless suggests that treatment of patchy reionisation is not critical for the training set.  The reason for this is clear on examining Figure~\ref{fig:qso slice}; at $z\sim 6$ quasar host haloes are expected to reside in regions that have already been substantially ionised by sources clustered around the host halo \citep{Lidz2007,Wyithe08}.  A bright quasar will also reionise neutral hydrogen islands in close proximity.  The homogeneous UV background model therefore results in \Lya{} absorption spectra that are very similar to those in the training set.

\subsection{Jeans smoothing and the IGM thermal history}

We examine the effect of model differences in the gas temperature and pressure (Jeans) smoothing scale relative to the training set in the middle and right columns of Figure~\ref{fig: Sherwood homog tests}.  The Jeans smoothing scale holds a memory of the past thermal state of the IGM; reionisation raises the gas temperature and over pressurises the gas, leading to increased smoothing of the gas distribution due to its dynamical response \citep[e.g.][]{Gnedin98,Rorai2017}.  This could be due to different reionisation histories, or X-ray pre-heating of the IGM before reionisation \citep{Davies23}.  Here we examine the former, using the five hydrodynamical simulations listed in Table~\ref{tab: Sherwood models}.  These models use rescaled photoheating rates from the \citet{Puchwein19} UV background model to achieve a hotter or colder IGM, or an earlier or later end to reionisation.  

The consequence of using \Lya{} proximity zone spectra constructed with different thermal histories can be significant for the neural network performance.  The P19-hot model (orange curves) in the middle column of Figure~\ref{fig: Sherwood homog tests} systematically over predicts the gas temperatures by $\sim 0.5 \sigma$ and normalised densities by $\sim 1\sigma$ in the proximity regions.    A similar result is shown in the right column of Figure~\ref{fig: Sherwood homog tests} where models with an earlier end to reionisation (green and red curves) also have temperatures and densities that are systematically overestimated by the neural network.  This is because the neural network, which has been trained on our fiducial model, incorrectly interprets the additional Jeans smoothing in these models as a result of a higher instantaneous gas temperatures.  A similar result was noted by \citet{Bolton12} (see their figure 6).  While these early-ending reionisation histories are inconsistent with observations that indicate reionisation ends at $z<6$ \citep[e.g.,][]{Bosman22,Qin2025}, it highlights the importance of parameter degeneracies in the training dataset.  A further source of confusion arises if the training dataset does not adequately sample the gas temperatures present in the test dataset. This is the case for some of the test dataset drawn from the P19-cold model.  The neural network is not able to recover the true gas temperatures accurately, predicting instead the higher temperatures contained in the training dataset.

In summary, if the underlying physical parameters in the \Lya{} proximity zone spectra are represented by those within the training data set then reasonable levels of prediction accuracy remain.  However, the failure of the network to produce accurate predictions for datasets with temperatures outside the training dataset and the degeneracy between the role of gas temperature and Jeans smoothing highlights the critical need for the neural network to be trained using an appropriately broad range of simulation data.  We therefore recommend consideration of this issue when applying field-level inference to observational data.


\section{Conclusions} \label{sec: conclusion}

Temperature measurements of the IGM are an important indirect probe of the timing of reionisation and the spectral shape of the ionising sources.  Although these measurements are most useful at redshifts during or soon after reionisation, existing studies at $z\sim 6$ are limited by the additional challenges caused by the saturation of \Lya{} absorption in an IGM with a neutral fraction greater than $\sim 10^{-4}$ \citep[][]{Bolton12}.  In this work, we therefore make field-level predictions of the temperature and normalised density of the IGM in the \Lya\ proximity zone of quasars towards the end of reionisation using a deep learning method trained on data from the Sherwood-Relics simulation.

The neural network performs extremely well on mock data when using training and prediction data with a well understood and characterised noise model. A median uncertainty of $\sigma = 0.10$ for the log of the optical depth-weighted temperature in each pixel is obtained, comparable to the $1 \sigma$ error on earlier measurements obtained using traditional summary statistics \citep{Bolton12}. 

We furthermore explore the impact of a variety of systematic uncertainties on the predictions generated by our model; variations in the noise model, realistic continuum errors, and changes in the spectral resolution. We find that, while lower signal-to-noise ratios lead to larger uncertainties on our predictions, the accuracy of the recovery remains high as long as the noise model used in the predictions has the same characteristics as the noise model used for the training data. If the level of noise in the predictions is not consistent with the training dataset, however, biases can be introduced into the predictions.  Realistic continuum errors derived from the PCA-based continuum fitting process presented by \citet{Davies18} only produce a small change in the gas temperature prediction performance. Similarly, tests of the neural network performance on mock spectra with lower spectral resolution  than our fiducial assumption of $R\sim 40,\,000$ show a decrease in precision while the recovery remains accurate.  However, the training dataset should again be matched as closely as possible to the spectral resolution of the test dataset.

The modelling assumptions used in the training dataset are also key for the successful prediction of observed lines of sight. We examined the robustness of our network by making predictions with spectra obtained using either different quasar absolute magnitudes, different treatments for the patchy UV background during reionisation, for quasars placed at random points instead of in the centre of massive haloes, and for changes in the Jeans smoothing scale of the IGM in the underlying simulations. The predictions of our model were largely unaffected by reionisation patchiness and quasar placement.  However changes to the Jeans smoothing scale caused systematic biases in the recovered \logTtau{} and \logDeltatau{},  whereas changes to the quasar absolute magnitude produced a bias in \logDeltatau{} only. This result highlights the need for a broad range of thermal histories and intrinsic quasar luminosities to be used in the neural network training step before predictions can be reliably made on observational data. 

In future work we plan to expand upon the work presented here using a neural network training dataset based on a greater range of physical models, allowing a first attempt at using a neural network to recover the IGM temperature from \Lya\ absorption in observed proximity zone at $z\sim 6$.  With high resolution spectra now available both from the Keck HIRES spectrograph and from upcoming surveys with the GHOST spectrograph \citep{Kalari24},  the prospects are now excellent for new constraints on the thermal proximity effect and the optically/UV bright lifetime of quasars \citep{Khrykin17}, as well as searching for evidence of the recent reionisation of neutral islands in quasar proximity zones due to elevated gas temperatures \citep{Sawyer25}. The latter would provide further, strong evidence in favour of a late end to reionisation at $z<6$.


\section*{Acknowledgements}
The simulations used in this work were performed using the Joliot Curie supercomputer at the Tr{\'e}s Grand Centre de Calcul (TGCC) and the Cambridge Service for Data Driven Discovery (CSD3), part of which is operated by the University of Cambridge Research Computing on behalf of the STFC DiRAC HPC Facility (www.dirac.ac.uk).  We acknowledge the Partnership for Advanced Computing in Europe (PRACE) for awarding us time on Joliot Curie in the 16th call. The DiRAC component of CSD3 was funded by BEIS capital funding via STFC capital grants ST/P002307/1 and ST/R002452/1 and STFC operations grant ST/R00689X/1.  This work also used the DiRAC@Durham facility managed by the Institute for Computational Cosmology on behalf of the STFC DiRAC HPC Facility. The equipment was funded by BEIS capital funding via STFC capital grants ST/P002293/1 and ST/R002371/1, Durham University and STFC operations grant ST/R000832/1. DiRAC is part of the National e-Infrastructure.  JSB and LC are supported by STFC consolidated grant ST/X000982/1.  Support by ERC Advanced Grant 320596 ‘The Emergence of Structure During the Epoch of Reionization’ is gratefully acknowledged. MGH has been supported by STFC consolidated grants ST/N000927/1 and ST/S000623/1. LCK acknowledges the support of a Royal Society University Research Fellowship (grant number URF$\backslash$R1$\backslash$251793). We thank Volker Springel for making \textsc{Gadget-4} available. We also thank Dominique Aubert for sharing the ATON code, Philip Parry for technical support, and Madeleine Wyburd for helpful discussions and comments. 

\section*{Data Availability}
All data and analysis code used in this work are available from the first author on reasonable request.  Further guidance on accessing the publicly available Sherwood-Relics simulation data may also be found at \url{https://www.nottingham.ac.uk/astronomy/sherwood-relics/}.


\bibliographystyle{mnras}
\bibliography{bibliography} 


\appendix

\section{Test of the training dataset size} \label{app: robustness tests section}

\begin{figure*}
    \includegraphics[width = \linewidth]{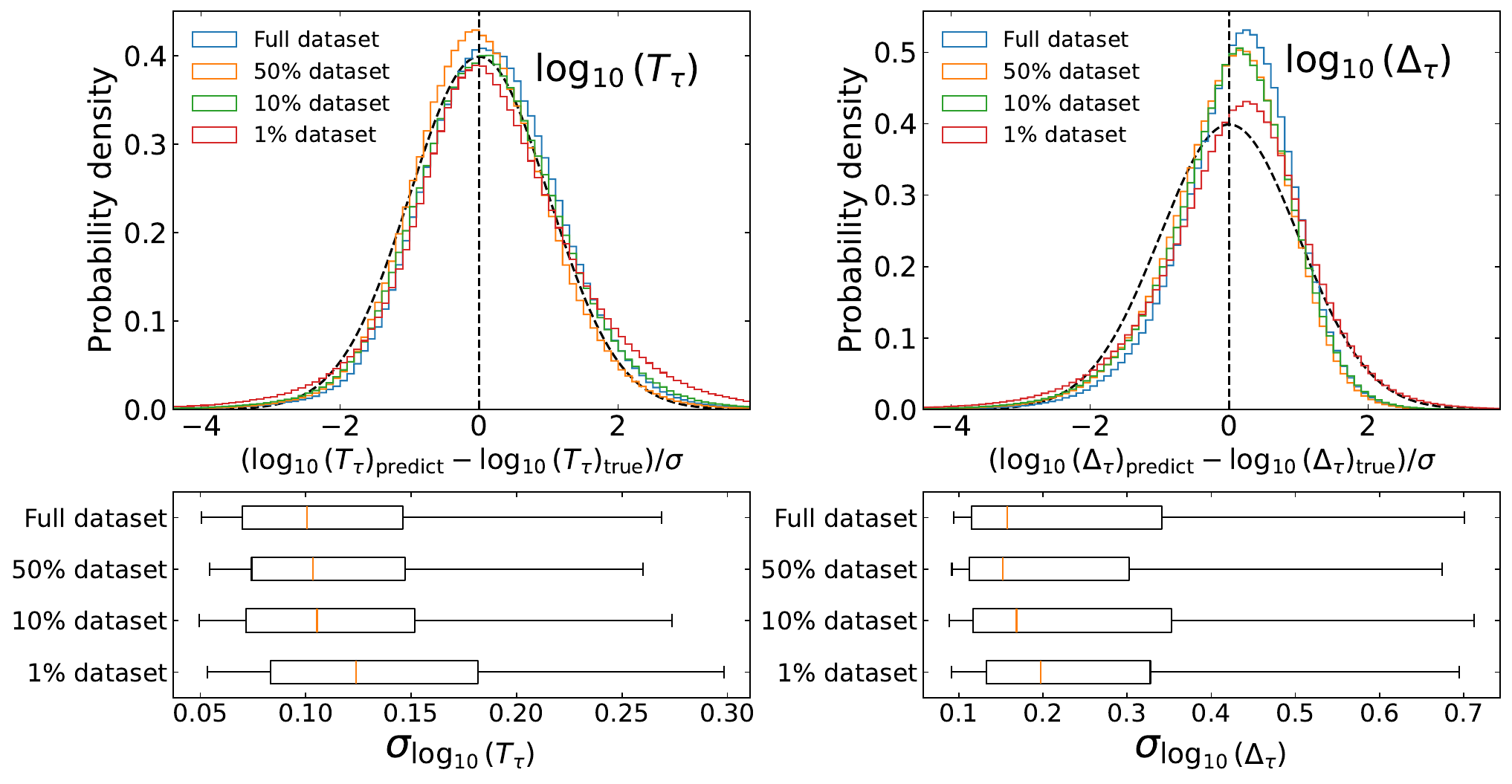}
    \vspace{-0.7cm}
    \caption{A test of the effect of training the model with different sized datasets: a full dataset (containing 297,000 simulated spectra), or a randomly selected subset of the full dataset, with 1, 10 or 50 per cent of the full dataset. The results are presented in the same style as Figure \ref{fig: all noise tests}.}
    \label{app: dataset size hist}
\end{figure*}

In this test we verify that our training dataset and validation datasets are large enough to effectively train the model.  If the dataset were too small we would increase the risk of over-fitting the data.  To test the effect of a smaller training dataset we take a randomly selected fraction of our full dataset (297,000 lines of sight) -- in this case either 1, 10 or 50 per cent --  and use this to train our network.  We then use each trained model to predict on 2874 lines of sight (the same number used in the predictions made from the full dataset). The results of the predictions are shown in Figure \ref{app: dataset size hist}. The predictions made from 1 per cent of the full dataset have an offset compared to the other training datasets, as well as larger errors. The model trained on 50 per cent of the full dataset, however, performs equally well to the full dataset, and so we can be confident that a larger dataset would not improve predictions. 

\section{Neural network performance with distance from the quasar} \label{app: radial recovery}

\begin{figure*}
    \includegraphics[width = \linewidth]{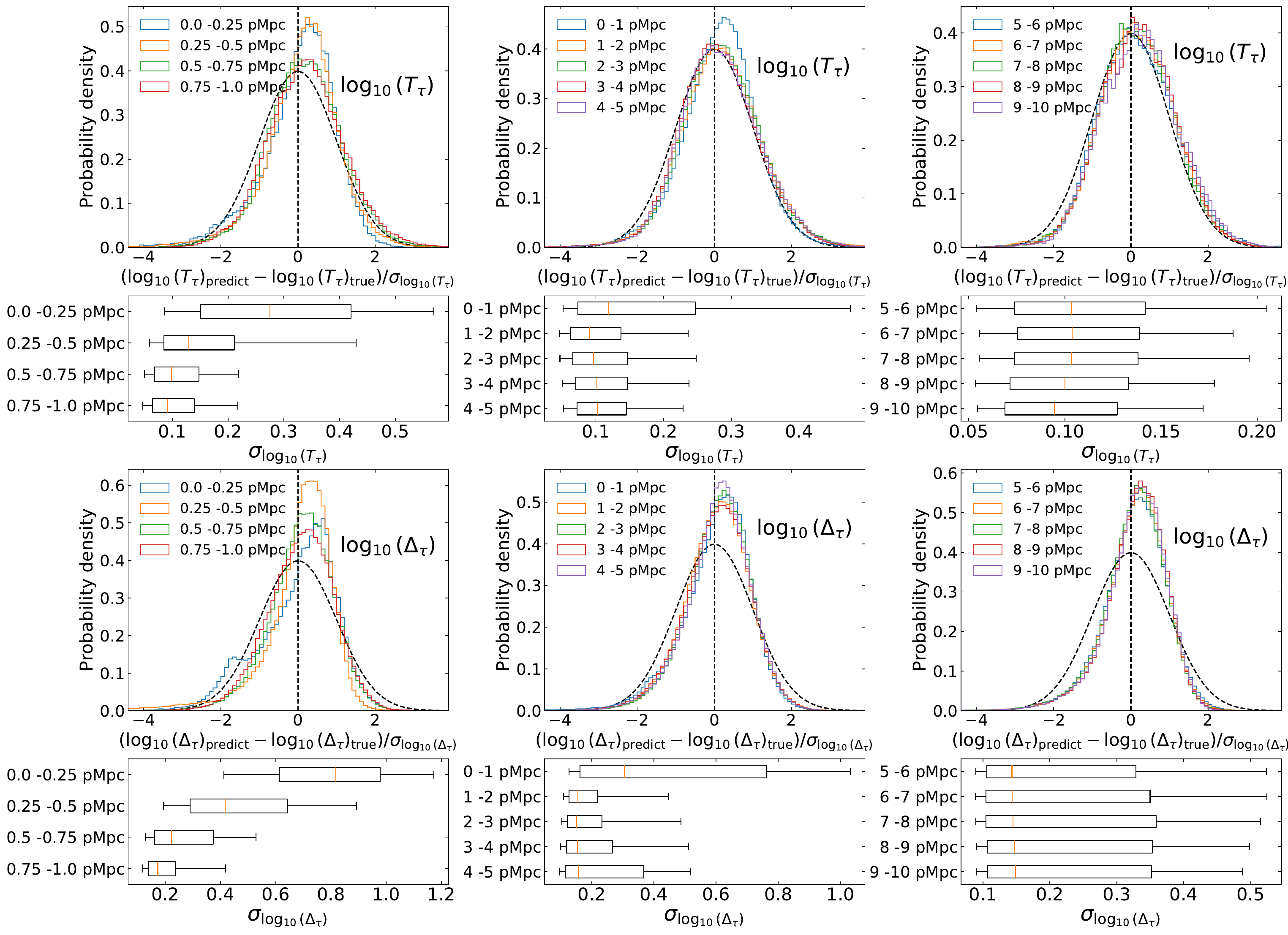}
    \vspace{-0.7cm}
    \caption{A test of the recovery of \logTtau{} and \logDeltatau{} as a function of distance from the quasar. Each panel is presented in the same style as Figure \ref{fig: all noise tests}, showing recovery of \logTtau{} (top) and \logDeltatau{} (bottom).  The left panel shows the recovery within $1\rm\, pMpc$ of the quasar in radial bins of width $0.25\rm\, pMpc$. The middle and right panels show the recovery from $0 - 10\rm\, pMpc$ in bins of width $1 \rm\,pMpc$. 
    }
    \label{fig: radial bins}
\end{figure*}

Figure \ref{fig: radial bins} shows the recovery of the logarithm of the optical depth weighted temperature and normalised density as a function of distance from the quasar.  Note the results are shown after applying the masking procedure described in Section \ref{subsec:example recovery}.  It is evident from the box-whisker plots that the precision of the recovery is lower within $\lesssim 0.5\rm\, pMpc$ of the quasar, while the accuracy remains acceptable with a slight bias by $<0.5\sigma$ toward higher temperatures and densities.  Parameter recovery at larger distances is typically excellent.

\section{Neural network performance split by input parameters} \label{app: recovery by training param}
\begin{figure*}
    \includegraphics[width = \linewidth]{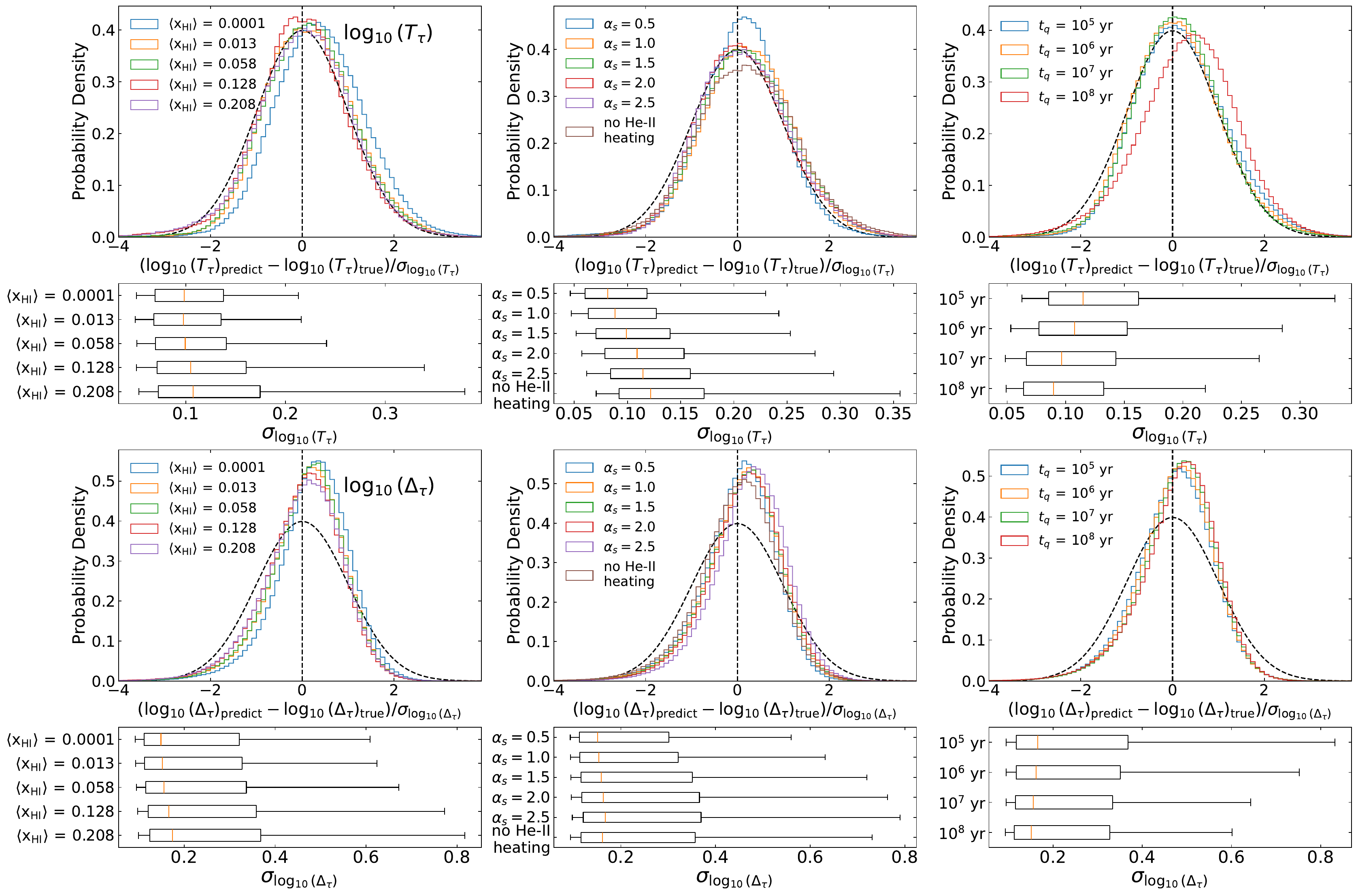}
    \vspace{-0.7cm}
    \caption{A test of the recovery of the model used in this work, split into the parameters we vary in the creation of our training, validation and test datasets. Each panel is presented in the same style as Figure \ref{fig: all noise tests}, showing recovery of \logTtau{} (top) and \logDeltatau{} (bottom). Left column: test data split by the initial volume averaged neutral hydrogen fraction of the hydrodynamical simulation used to construct the spectra. 
    Middle column: test data split by the quasar EUV spectral index. Note the `no He-II heating' curve is described in Section \ref{subsec:dataset} and uses $\alpha_s$ = 1.5. 
    Right column: test data split by the optically/UV bright quasar lifetime, in intervals of 1 dex from $10^5$ yr to $10^8$ yr. }
    \label{fig:inputpar}
\end{figure*}

When creating the dataset to train and test our neural network, we use a variety of different initial volume averaged neutral hydrogen fractions, \meanxHI{}, quasar EUV spectral indices, \alphas{}, and quasar optically bright/UV lifetimes,  $t_{\rm q}$.  In Figure~\ref{fig:inputpar} we explore the recovery of temperature and normalised density by the neural network when the test data is split into these parameter variations.  We find the recovery for each subset is typically excellent with the exception of optically/UV bright lifetimes of $t_{\rm q}=10^8$ yr. This is a parameter value that lies at the upper edge of the range considered in this work.  It is therefore likely the bias for the $t_{\rm q}=10^8$ yr subset is because the large ionised regions which result in these models --  that can often also have gas temperatures that are cooler due to additional adiabatic cooling -- are not sufficiently well represented within the training dataset.

\bsp	
\label{lastpage}
\end{document}